\documentclass[twocolumn,twocolappendix]{aastex702}

\usepackage{multirow}
\usepackage{placeins}
\usepackage{tabularx}
\usepackage{xspace}

\newcommand{\fiberassign}{\texttt{fiberassign}\xspace}

\newlength{\tabwidth}
\newlength{\smalltabwidth}
\newlength{\bigtabwidth}
\newcommand{\dark}{\texttt{DARK}}
\newcommand{\bright}{\texttt{BRIGHT}}
\newcommand{\backup}{\texttt{BACKUP}}

\begin{document}

\title{
\fiberassign: Assigning Fibers to Targets for the Dark Energy Spectroscopic Instrument
}


\suppressAffiliations
\correspondingauthor{D.~Green}

\author[0000-0002-0676-3661, gname='Dylan', sname='Green']{D.~Green}
\affiliation{Lawrence Berkeley National Laboratory, 1 Cyclotron Road, Berkeley, CA 94720, USA}
\email{dylangreen@lbl.gov}

\author[0000-0003-3510-7134, gname='Theodore', sname='Kisner']{T.~Kisner}
\affiliation{Lawrence Berkeley National Laboratory, 1 Cyclotron Road, Berkeley, CA 94720, USA}
\email{tskisner@lbl.gov}

\author[0000-0000-0000-0000,gname='Dustin', sname='Lang']{D.~Lang}
\affiliation{Perimeter Institute for Theoretical Physics, 31 Caroline St. North, Waterloo, ON N2L 2Y5, Canada}
\email{dlang@perimeterinstitute.ca}

\author[0000-0001-5999-7923, gname='Anand', sname='Raichoor']{A.~Raichoor}
\affiliation{Universit\'e Paris Cit\'e, CNRS, Astroparticule et Cosmologie, F-75013 Paris, France}
\affiliation{Lawrence Berkeley National Laboratory, 1 Cyclotron Road, Berkeley, CA 94720, USA}
\email{raichoor@apc.in2p3.fr}

\author[0000-0002-2890-3725, gname='Jaime E.', sname='Forero-Romero']{J.~E.~Forero-Romero}
\affiliation{Departamento de F\'isica, Universidad de los Andes, Cra. 1 No. 18A-10, Edificio Ip, CP 111711, Bogot\'a, Colombia}
\affiliation{Observatorio Astron\'omico, Universidad de los Andes, Cra. 1 No. 18A-10, Edificio H, CP 111711 Bogot\'a, Colombia}
\email{je.forero@uniandes.edu.co}

\author[0000-0003-4162-6619, gname='Stephen', sname='Bailey']{S.~Bailey}
\affiliation{Lawrence Berkeley National Laboratory, 1 Cyclotron Road, Berkeley, CA 94720, USA}
\email{stephenbailey@lbl.gov}

\author[0000-0001-9912-5070, gname='Martin J.', sname='White']{M.~White}
\affiliation{Department of Physics, University of California, Berkeley, 366 LeConte Hall MC 7300, Berkeley, CA 94720-7300, USA}
\affiliation{University of California, Berkeley, 110 Sproul Hall \#5800 Berkeley, CA 94720, USA}
\email{mwhite@berkeley.edu}

\author[0000-0003-2748-0641, gname='Robert', sname='Cahn']{R.~N.~Cahn}
\affiliation{Lawrence Berkeley National Laboratory, 1 Cyclotron Road, Berkeley, CA 94720, USA}
\email{rncahn@lbl.gov}

\author[0000-0000-0000-0000,gname='Sarah', sname='Eftekharzadeh']{S.~Eftekharzadeh}
\affiliation{Universities Space Research Association, NASA Ames Research Centre}
\email{seftekharzadeh@usra.edu}

\author[0000-0002-6731-9329, gname='Claire', sname='Lamman']{C.~Lamman}
\affiliation{The Ohio State University, Columbus, 43210 OH, USA}
\email{lamman.1@osu.edu}

\author[0000-0002-3569-7421, gname='Edward', sname='Schlafly']{E.~F.~Schlafly}
\affiliation{Space Telescope Science Institute, 3700 San Martin Drive, Baltimore, MD 21218, USA}
\email{eschlafly@stsci.edu}

\author[0000-0000-0000-0000,gname='David', sname='Schlegel']{D.~Schlegel}
\affiliation{Lawrence Berkeley National Laboratory, 1 Cyclotron Road, Berkeley, CA 94720, USA}
\email{djschlegel@lbl.gov}

\author[0000-0002-5166-8671, gname='Lucas', sname='Napolitano']{L.~Napolitano}
\affiliation{Department of Physics \& Astronomy, University  of Wyoming, 1000 E. University, Dept.~3905, Laramie, WY 82071, USA}
\email{lucas.napolitano@noirlab.edu}

\author[0000-0000-0000-0000,gname='Jessica Nicole', sname='Aguilar']{J.~Aguilar}
\affiliation{Lawrence Berkeley National Laboratory, 1 Cyclotron Road, Berkeley, CA 94720, USA}
\email{jaguilar@lbl.gov}

\author[0000-0001-6098-7247, gname='Steven', sname='Ahlen']{S.~Ahlen}
\affiliation{Department of Physics, Boston University, 590 Commonwealth Avenue, Boston, MA 02215 USA}
\email{ahlen@bu.edu}

\author[0000-0001-7600-5148, gname='Eric', sname='Armengaud']{E.~Armengaud}
\affiliation{IRFU, CEA, Universit\'{e} Paris-Saclay, F-91191 Gif-sur-Yvette, France}
\email{eric.armengaud@cea.fr}

\author[0000-0001-5537-4710, gname='Segev', sname='BenZvi']{S.~BenZvi}
\affiliation{Department of Physics \& Astronomy, University of Rochester, 206 Bausch and Lomb Hall, P.O. Box 270171, Rochester, NY 14627-0171, USA}
\email{sbenzvi@ur.rochester.edu}

\author[0000-0003-0467-5438, gname='Florian', sname='Beutler']{F.~Beutler}
\affiliation{Institute for Astronomy, University of Edinburgh, Royal Observatory, Blackford Hill, Edinburgh EH9 3HJ, UK}
\email{florian.beutler@ed.ac.uk}

\author[0000-0001-9712-0006, gname='Davide', sname='Bianchi']{D.~Bianchi}
\affiliation{Dipartimento di Fisica ``Aldo Pontremoli'', Universit\`a degli Studi di Milano, Via Celoria 16, I-20133 Milano, Italy}
\affiliation{INAF-Osservatorio Astronomico di Brera, Via Brera 28, 20122 Milano, Italy}
\email{davide.bianchi1@unimi.it}

\author[0000-0002-8934-0954, gname='Allyson', sname='Brodzeller']{A.~Brodzeller}
\affiliation{Lawrence Berkeley National Laboratory, 1 Cyclotron Road, Berkeley, CA 94720, USA}
\email{AllysonBrodzeller@lbl.gov}

\author[0000-0000-0000-0000,gname='David', sname='Brooks']{D.~Brooks}
\affiliation{Department of Physics \& Astronomy, University College London, Gower Street, London, WC1E 6BT, UK}
\email{david.brooks@ucl.ac.uk}

\author[0000-0003-3044-5150, gname='Aurelio', sname='Carnero Rosell']{A.~Carnero Rosell}
\affiliation{Departamento de Astrof\'{\i}sica, Universidad de La Laguna (ULL), E-38206, La Laguna, Tenerife, Spain}
\affiliation{Instituto de Astrof\'{\i}sica de Canarias, C/ V\'{\i}a L\'{a}ctea, s/n, E-38205 La Laguna, Tenerife, Spain}
\email{acarnero@iac.es}

\author[0000-0001-8996-4874, gname='Edmond', sname='Chaussidon']{E.~Chaussidon}
\affiliation{Lawrence Berkeley National Laboratory, 1 Cyclotron Road, Berkeley, CA 94720, USA}
\email{echaussidon@lbl.gov}

\author[0000-0000-0000-0000,gname='Todd', sname='Claybaugh']{T.~Claybaugh}
\affiliation{Lawrence Berkeley National Laboratory, 1 Cyclotron Road, Berkeley, CA 94720, USA}
\email{tmclaybaugh@lbl.gov}

\author[0000-0002-2169-0595, gname='Andrei', sname='Cuceu']{A.~Cuceu}
\affiliation{Lawrence Berkeley National Laboratory, 1 Cyclotron Road, Berkeley, CA 94720, USA}
\email{acuceu@lbl.gov}

\author[0000-0002-0553-3805, gname='Kyle', sname='Dawson']{K.~S.~Dawson}
\affiliation{Department of Physics and Astronomy, The University of Utah, 115 South 1400 East, Salt Lake City, UT 84112, USA}
\email{kdawson@astro.utah.edu}

\author[0000-0002-1769-1640, gname='Axel ', sname='de la Macorra']{A.~de la Macorra}
\affiliation{Instituto de F\'{\i}sica, Universidad Nacional Aut\'{o}noma de M\'{e}xico,  Circuito de la Investigaci\'{o}n Cient\'{\i}fica, Ciudad Universitaria, Cd. de M\'{e}xico  C.~P.~04510,  M\'{e}xico}
\email{macorra@fisica.unam.mx}

\author[0000-0002-5665-7912, gname='Biprateep', sname='Dey']{Biprateep~Dey}
\affiliation{Department of Astronomy \& Astrophysics, University of Toronto, Toronto, ON M5S 3H4, Canada}
\affiliation{Department of Physics \& Astronomy and Pittsburgh Particle Physics, Astrophysics, and Cosmology Center (PITT PACC), University of Pittsburgh, 3941 O'Hara Street, Pittsburgh, PA 15260, USA}
\email{b.dey@utoronto.ca}

\author[0000-0002-3369-3718, gname='Zhejie', sname='Ding']{Z.~Ding}
\affiliation{University of Chinese Academy of Sciences, Nanjing 211135, People's Republic of China.}
\email{dingzhejie@ucas.ac.cn}

\author[0000-0000-0000-0000,gname='Peter', sname='Doel']{P.~Doel}
\affiliation{Department of Physics \& Astronomy, University College London, Gower Street, London, WC1E 6BT, UK}
\email{apd@star.ucl.ac.uk}

\author[0000-0003-4992-7854, gname='Simone', sname='Ferraro']{S.~Ferraro}
\affiliation{Lawrence Berkeley National Laboratory, 1 Cyclotron Road, Berkeley, CA 94720, USA}
\affiliation{University of California, Berkeley, 110 Sproul Hall \#5800 Berkeley, CA 94720, USA}
\email{sferraro@lbl.gov}

\author[0000-0002-3033-7312, gname='Andreu', sname='Font-Ribera']{A.~Font-Ribera}
\affiliation{Instituci\'{o} Catalana de Recerca i Estudis Avan\c{c}ats, Passeig de Llu\'{\i}s Companys, 23, 08010 Barcelona, Spain}
\affiliation{Institut de F\'{i}sica d’Altes Energies (IFAE), The Barcelona Institute of Science and Technology, Edifici Cn, Campus UAB, 08193 Bellaterra (Barcelona), Spain}
\email{afont@ifae.es}

\author[0000-0001-9632-0815, gname='Enrique', sname='Gaztañaga']{E.~Gaztañaga}
\affiliation{Institut d'Estudis Espacials de Catalunya (IEEC), c/ Esteve Terradas 1, Edifici RDIT, Campus PMT-UPC, 08860 Castelldefels, Spain}
\affiliation{Institute of Cosmology and Gravitation, University of Portsmouth, Dennis Sciama Building, Portsmouth, PO1 3FX, UK}
\affiliation{Institute of Space Sciences, ICE-CSIC, Campus UAB, Carrer de Can Magrans s/n, 08913 Bellaterra, Barcelona, Spain}
\email{gaztanaga@gmail.com}

\author[0000-0003-3142-233X, gname='Satya ', sname='Gontcho A Gontcho']{Satya~{Gontcho A Gontcho}}
\affiliation{University of Virginia, Department of Astronomy, Charlottesville, VA 22904, USA}
\email{satya@virginia.edu}

\author[0000-0003-4089-6924, gname='Alma Xochitl ', sname='Gonzalez Morales']{A.~X.~Gonzalez-Morales}
\affiliation{Departamento de F\'{\i}sica, DCI-Campus Le\'{o}n, Universidad de Guanajuato, Loma del Bosque 103, Le\'{o}n, Guanajuato C.~P.~37150, M\'{e}xico}
\email{gonzalez.alma@ugto.mx}

\author[0000-0000-0000-0000,gname='Gaston', sname='Gutierrez']{G.~Gutierrez}
\affiliation{Fermi National Accelerator Laboratory, PO Box 500, Batavia, IL 60510, USA}
\email{gaston@fnal.gov}

\author[0000-0001-9822-6793, gname='Julien', sname='Guy']{J.~Guy}
\affiliation{Lawrence Berkeley National Laboratory, 1 Cyclotron Road, Berkeley, CA 94720, USA}
\email{jguy@lbl.gov}

\author[0000-0003-1197-0902, gname='ChangHoon', sname='Hahn']{C.~Hahn}
\affiliation{Department of Astronomy, University of Texas at Austin, 2515 Speedway, TX 78712, USA}
\email{changhoon.hahn@utexas.edu}

\author[0000-0002-6550-2023, gname='Klaus', sname='Honscheid']{K.~Honscheid}
\affiliation{Center for Cosmology and AstroParticle Physics, The Ohio State University, 191 West Woodruff Avenue, Columbus, OH 43210, USA}
\affiliation{Department of Physics, The Ohio State University, 191 West Woodruff Avenue, Columbus, OH 43210, USA}
\affiliation{The Ohio State University, Columbus, 43210 OH, USA}
\email{kh@physics.osu.edu}

\author[0000-0001-6558-0112, gname='Dragan', sname='Huterer']{D.~Huterer}
\affiliation{Department of Physics, University of Michigan, 450 Church Street, Ann Arbor, MI 48109, USA}
\affiliation{University of Michigan, 500 S. State Street, Ann Arbor, MI 48109, USA}
\email{huterer@umich.edu}

\author[0000-0001-8528-3473, gname='Jorge', sname='Jimenez']{J.~Jimenez}
\affiliation{Institut de F\'{i}sica d’Altes Energies (IFAE), The Barcelona Institute of Science and Technology, Edifici Cn, Campus UAB, 08193 Bellaterra (Barcelona), Spain}
\email{jjimenez@ifae.es}

\author[0000-0002-0000-2394, gname='Stephanie', sname='Juneau']{S.~Juneau}
\affiliation{NSF NOIRLab, 950 N. Cherry Ave., Tucson, AZ 85719, USA}
\email{stephanie.juneau@noirlab.edu}

\author[0000-0002-5652-8870, gname='Tanveer', sname='Karim']{T.~Karim}
\affiliation{Department of Astronomy \& Astrophysics, University of Toronto, Toronto, ON M5S 3H4, Canada}
\email{tanveer.karim@utoronto.ca}

\author[0000-0002-8828-5463, gname='David', sname='Kirkby']{D.~Kirkby}
\affiliation{Department of Physics and Astronomy, University of California, Irvine, 92697, USA}
\email{dkirkby@uci.edu}

\author[0000-0003-2644-135X, gname='Sergey', sname='Koposov']{S.~E.~Koposov}
\affiliation{Institute for Astronomy, University of Edinburgh, Royal Observatory, Blackford Hill, Edinburgh EH9 3HJ, UK}
\affiliation{Institute of Astronomy, University of Cambridge, Madingley Road, Cambridge CB3 0HA, UK}
\email{skoposov@ed.ac.uk}

\author[0000-0001-6356-7424, gname='Anthony', sname='Kremin']{A.~Kremin}
\affiliation{Lawrence Berkeley National Laboratory, 1 Cyclotron Road, Berkeley, CA 94720, USA}
\email{akremin@lbl.gov}

\author[0000-0003-1838-8528, gname='Martin', sname='Landriau']{M.~Landriau}
\affiliation{Lawrence Berkeley National Laboratory, 1 Cyclotron Road, Berkeley, CA 94720, USA}
\email{mlandriau@lbl.gov}

\author[0000-0001-7178-8868, gname='Laurent', sname='Le Guillou']{L.~Le~Guillou}
\affiliation{Sorbonne Universit\'{e}, CNRS/IN2P3, Laboratoire de Physique Nucl\'{e}aire et de Hautes Energies (LPNHE), FR-75005 Paris, France}
\email{llg@lpnhe.in2p3.fr}

\author[0000-0003-1887-1018, gname='Michael', sname='Levi']{M.~E.~Levi}
\affiliation{Lawrence Berkeley National Laboratory, 1 Cyclotron Road, Berkeley, CA 94720, USA}
\email{melevi@lbl.gov}

\author[0000-0003-4962-8934, gname='Marc', sname='Manera']{M.~Manera}
\affiliation{Departament de F\'{i}sica, Serra H\'{u}nter, Universitat Aut\`{o}noma de Barcelona, 08193 Bellaterra (Barcelona), Spain}
\affiliation{Institut de F\'{i}sica d’Altes Energies (IFAE), The Barcelona Institute of Science and Technology, Edifici Cn, Campus UAB, 08193 Bellaterra (Barcelona), Spain}
\email{mmanera@ifae.es}

\author[0000-0002-4279-4182, gname='Paul', sname='Martini']{P.~Martini}
\affiliation{Center for Cosmology and AstroParticle Physics, The Ohio State University, 191 West Woodruff Avenue, Columbus, OH 43210, USA}
\affiliation{Department of Astronomy, The Ohio State University, 4055 McPherson Laboratory, 140 W 18th Avenue, Columbus, OH 43210, USA}
\affiliation{The Ohio State University, Columbus, 43210 OH, USA}
\email{martini.10@osu.edu}

\author[0000-0002-1125-7384, gname='Aaron', sname='Meisner']{A.~Meisner}
\affiliation{NSF NOIRLab, 950 N. Cherry Ave., Tucson, AZ 85719, USA}
\email{aaron.meisner@noirlab.edu}

\author[0000-0002-6610-4836, gname='Ramon', sname='Miquel']{R.~Miquel}
\affiliation{Instituci\'{o} Catalana de Recerca i Estudis Avan\c{c}ats, Passeig de Llu\'{\i}s Companys, 23, 08010 Barcelona, Spain}
\affiliation{Institut de F\'{i}sica d’Altes Energies (IFAE), The Barcelona Institute of Science and Technology, Edifici Cn, Campus UAB, 08193 Bellaterra (Barcelona), Spain}
\email{rmiquel@ifae.es}

\author[0000-0002-2733-4559, gname='John', sname='Moustakas']{J.~Moustakas}
\affiliation{Department of Physics and Astronomy, Siena University, 515 Loudon Road, Loudonville, NY 12211, USA}
\email{jmoustakas@siena.edu}

\author[0000-0000-0000-0000,gname='Adam', sname='Myers']{A.~D.~Myers}
\affiliation{Department of Physics \& Astronomy, University  of Wyoming, 1000 E. University, Dept.~3905, Laramie, WY 82071, USA}
\email{amyers14@uwyo.edu}

\author[0000-0001-9070-3102, gname='Seshadri', sname='Nadathur']{S.~Nadathur}
\affiliation{Institute of Cosmology and Gravitation, University of Portsmouth, Dennis Sciama Building, Portsmouth, PO1 3FX, UK}
\email{seshadri.nadathur@port.ac.uk}

\author[0000-0002-4637-2868, gname='Enrique', sname='Paillas']{E.~Paillas}
\affiliation{Instituto de Estudios Astrof\'isicos, Facultad de Ingenier\'ia y Ciencias, Universidad Diego Portales, Av. Ej\'ercito Libertador 441, Santiago, Chile}
\email{enrique.paillas@udp.cl}

\author[0000-0003-3188-784X, gname='Nathalie', sname='Palanque-Delabrouille']{N.~Palanque-Delabrouille}
\affiliation{IRFU, CEA, Universit\'{e} Paris-Saclay, F-91191 Gif-sur-Yvette, France}
\affiliation{Lawrence Berkeley National Laboratory, 1 Cyclotron Road, Berkeley, CA 94720, USA}
\email{npalanque-delabrouille@lbl.gov}

\author[0000-0002-0644-5727, gname='Will', sname='Percival']{W.~J.~Percival}
\affiliation{Department of Physics and Astronomy, University of Waterloo, 200 University Ave W, Waterloo, ON N2L 3G1, Canada}
\affiliation{Perimeter Institute for Theoretical Physics, 31 Caroline St. North, Waterloo, ON N2L 2Y5, Canada}
\affiliation{Waterloo Centre for Astrophysics, University of Waterloo, 200 University Ave W, Waterloo, ON N2L 3G1, Canada}
\email{will.percival@uwaterloo.ca}

\author[0000-0001-7145-8674, gname='Francisco', sname='Prada']{F.~Prada}
\affiliation{Instituto de Astrof\'{i}sica de Andaluc\'{i}a (CSIC), Glorieta de la Astronom\'{i}a, s/n, E-18008 Granada, Spain}
\email{fprada@iaa.es}

\author[0000-0002-4940-3009, gname='Ragadeepika', sname='Pucha']{Ragadeepika.~Pucha}
\affiliation{Department of Physics and Astronomy, The University of Utah, 115 South 1400 East, Salt Lake City, UT 84112, USA}
\affiliation{Steward Observatory, University of Arizona, 933 N. Cherry Avenue, Tucson, AZ 85721, USA}
\email{dr.raga.pucha@gmail.com}

\author[0000-0001-6979-0125, gname='Ignasi', sname='Pérez-Ràfols']{I.~P\'erez-R\`afols}
\affiliation{Departament de F\'isica, EEBE, Universitat Polit\`ecnica de Catalunya, c/Eduard Maristany 10, 08930 Barcelona, Spain}
\email{ignasi.perez.rafols@upc.edu}

\author[0000-0002-3500-6635, gname='Corentin', sname='Ravoux']{C.~Ravoux}
\affiliation{Universit\'{e} Clermont-Auvergne, CNRS, LPCA, 63000 Clermont-Ferrand, France}
\email{corentin.ravoux@clermont.in2p3.fr}

\author[0000-0003-4349-6424, gname='Antoine', sname='Rocher']{A.~Rocher}
\affiliation{Institute of Physics, Laboratory of Astrophysics, \'{E}cole Polytechnique F\'{e}d\'{e}rale de Lausanne (EPFL), Observatoire de Sauverny, Chemin Pegasi 51, CH-1290 Versoix, Switzerland}
\email{antoine.rocher@epfl.ch}

\author[0000-0002-7522-9083, gname='Ashley J.', sname='Ross']{A.~J.~Ross}
\affiliation{Center for Cosmology and AstroParticle Physics, The Ohio State University, 191 West Woodruff Avenue, Columbus, OH 43210, USA}
\affiliation{Department of Astronomy, The Ohio State University, 4055 McPherson Laboratory, 140 W 18th Avenue, Columbus, OH 43210, USA}
\affiliation{The Ohio State University, Columbus, 43210 OH, USA}
\email{ross.1333@osu.edu}

\author[0000-0000-0000-0000,gname='Graziano', sname='Rossi']{G.~Rossi}
\affiliation{Department of Physics and Astronomy, Sejong University, 209 Neungdong-ro, Gwangjin-gu, Seoul 05006, Republic of Korea}
\email{graziano@sejong.ac.kr}

\author[0000-0002-0394-0896, gname='Rossana', sname='Ruggeri']{R.~Ruggeri}
\affiliation{Queensland University of Technology,  School of Chemistry \& Physics, George St, Brisbane 4001, Australia}
\email{rossana.ruggeri@qut.edu.au}

\author[0000-0002-9646-8198, gname='Eusebio', sname='Sanchez']{E.~Sanchez}
\affiliation{CIEMAT, Avenida Complutense 40, E-28040 Madrid, Spain}
\email{eusebio.sanchez@ciemat.es}

\author[0000-0002-0408-5633, gname='Christoph', sname='Saulder']{C.~Saulder}
\affiliation{Max Planck Institute for Extraterrestrial Physics, Gie\ss enbachstra\ss e 1, 85748 Garching, Germany}
\email{csaulder@mpe.mpg.de}

\author[0000-0003-3449-8583, gname='Ray', sname='Sharples']{R.~Sharples}
\affiliation{Centre for Advanced Instrumentation, Department of Physics, Durham University, South Road, Durham DH1 3LE, UK}
\affiliation{Institute for Computational Cosmology, Department of Physics, Durham University, South Road, Durham DH1 3LE, UK}
\email{r.m.sharples@durham.ac.uk}

\author[0000-0002-3461-0320, gname='Joseph Harry', sname='Silber']{J.~Silber}
\affiliation{Lawrence Berkeley National Laboratory, 1 Cyclotron Road, Berkeley, CA 94720, USA}
\email{jhsilber@lbl.gov}

\author[0000-0002-2949-2155, gname='Małgorzata', sname='Siudek']{M.~Siudek}
\affiliation{Institute of Space Sciences, ICE-CSIC, Campus UAB, Carrer de Can Magrans s/n, 08913 Bellaterra, Barcelona, Spain}
\affiliation{Instituto de Astrof\'{\i}sica de Canarias, C/ V\'{\i}a L\'{a}ctea, s/n, E-38205 La Laguna, Tenerife, Spain}
\email{msiudek@iac.es}

\author[0000-0003-1704-0781, gname='Gregory', sname='Tarlé']{G.~Tarl\'{e}}
\affiliation{University of Michigan, 500 S. State Street, Ann Arbor, MI 48109, USA}
\email{gtarle@umich.edu}

\author[0009-0001-2732-8431, gname='Rajeev', sname='Vaisakh']{R.~Vaisakh}
\affiliation{Department of Physics, Southern Methodist University, 3215 Daniel Avenue, Dallas, TX 75275, USA}
\email{vvaisakh@smu.edu}

\author[0000-0000-0000-0000,gname='Benjamin Alan', sname='Weaver']{B.~A.~Weaver}
\affiliation{NSF NOIRLab, 950 N. Cherry Ave., Tucson, AZ 85719, USA}
\email{benjamin.weaver@noirlab.edu}

\author[0000-0001-5146-8533, gname='Christophe', sname='Yèche']{C.~Yèche}
\affiliation{IRFU, CEA, Universit\'{e} Paris-Saclay, F-91191 Gif-sur-Yvette, France}
\email{christophe.yeche@cea.fr}

\author[0000-0001-5381-4372, gname='Rongpu', sname='Zhou']{R.~Zhou}
\affiliation{Lawrence Berkeley National Laboratory, 1 Cyclotron Road, Berkeley, CA 94720, USA}
\email{rongpuzhou@lbl.gov}

\collaboration{100}{}

\begin{abstract}

We present \fiberassign, the fiber-to-target assignment algorithm developed for the Dark Energy Spectroscopic Instrument (DESI). \fiberassign is designed to 
quickly, efficiently and deterministically assign a focal plane of fibers to a subset of all potentially observable targets. 
\fiberassign reliably handles an evolving focal plane model to generate reproducible fiber assignments for given survey and observation
parameters.
In this work
we detail the \fiberassign algorithm, which is designed to be survey-independent, and outline its use by the DESI collaboration during
Run 1a.
We analyze the results of this survey's fiber assignment over the course of this survey to demonstrate the effectiveness and completeness
of the \fiberassign algorithm, specifically in regards to the DESI science case.

\end{abstract}


\section{Introduction} 

The Dark Energy Spectroscopic Instrument (DESI) is a highly multiplexed Stage-IV fiber-fed spectroscopic 
survey with a focal plane consisting of 5000 robotic fiber positioners. 
Each one of these positioners positions a single fiber that is capable of obtaining a spectrum simultaneously with and independently of all other fibers \citep{2013arXive-prints...DESIExperimentWhitepaper, 2024Astron.J....OverviewFiberSystem, 2024Astron.J....OpticalCorrectorDark}.  
 
DESI was originally designed to fulfill its science requirements in a five-year survey (referred to as Run 1a) \citep{2016arXive-prints...DESIExperimentParta, 2016arXive-prints...DESIExperimentPart}. These
science goals include the most precise measurement of the expansion history of the Universe
ever obtained. DESI has been expanded to an eight-year, 17,000 deg$^2$ survey, through the
addition of additional survey area and depth in a program referred to as Run 1b. The eight-year survey aims to capture more than 60 million 
galaxies and quasars with approximately 26,700 pointings of the Mayall telescope.

For each observation, DESI runs a complex pipeline both before and after the exposure. 
At the start of the survey the target selection algorithms determine which targets are observable in the given observing conditions \citep{2023AJ...TargetselectionPipelineDark}. 
At exposure time this list of targets is assigned, where possible, to fibers for the upcoming exposure. 
The fiber positioners' current positions are determined and the fibers moved into position 
to observe \citep{2023Astron.J....RoboticMultiobjectFocal}.

After an exposure is taken the exposure is processed by the main DESI data processing
pipeline, which outputs flux-calibrated spectra along with a variety of derived data products,
including estimated redshifts and spectral classifications (that is, 
STAR, GALAXY or QUASAR) \citep{2023AJ...SpectroscopicDataProcessing}.
Each morning, following the processing of the data, the survey operations team validates the fiber-to-target assignments to ensure 
reproducibility.

Many previous fiber-fed spectroscopic surveys, for example the Extended Baryon Oscillation Spectroscopic
Survey (eBOSS), used individually 
plugged ``plates'' of fibers \citep{2016Astron.J....SDSSIVExtendedBaryon, 2017Astron.J....SloanDigitalSky}. 
These plates were designed with holes drilled in advance. Prior to the night of observation for a given plate
the plate would have its holes plugged with fibers. Current surveys, including DESI, use
robotically positioned fibers that can be moved between observations. 

Early robotically or automatically positioned fiber fed instruments arranged positioners in
a ``fishermen-around-the-pond'' style, with only at most a few hundred fibers. These instruments
positioned their fibers by moving arms attached to each fiber along radial lines, and each
fiber was thus constrained to a small roughly radial region. Some examples of these instruments
and their associated fiber assignment algorithms include 
the MX Spectrometer \citep{1986Instrum.Astron.VI...DeploymentMxSpectrometer}, 
the Meudon-ESO Fiber Optical Spectrograph (MEFOS) \citep{1993...MultiObjectSpectroscopyOptical}, 
and the 2 degree field (2df) survey \citep{2002Mon.Not.R.Astron.Soc....AngloAustralianObservatory2dF}.


DESI, like several current and planned instruments, uses robotic fiber positioners packed into the focal plane. 
Each robot can place its fiber at any position within its patrol radius.
Many other instruments use a similar design, including the Sloan Digital Sky Survey V (SDSS V, \cite{2026Astron.J....SloanDigitalSky}),
the 4-meter Multi-Object Spectroscopic Telescope (4MOST, \cite{2019TheMessenger...4MOSTProjectOverview}), 
and the Prime Focus Spectrograph (PFS, \cite{2016...PrimeFocusSpectrograph}). The William Herschel Telescope Enhanced Area Velocity Explorer (WEAVE, \cite{2024Mon.Not.R.Astron.Soc....WidefieldMultiplexedSpectroscopic}) is another current generation robotic instrument that uses ``fishermen-around-the-pond''
positioners (and is an evolution of the 2df instrument). 
Each of these surveys has unique (possibly overlapping) science goals driven by the different
constraints of each survey and instrument design, but their fiber assignment algorithms are the most
directly comparable to DESI. In particular, these algorithms include
a linear programming algorithm called \texttt{robostrategy} (SDSS-V, \cite{2026Astron.J....RobostrategyFieldTarget}),
a probabilistic algorithm (4MOST, \cite{2020A&A...ProbabilisticFibretotargetAssignment}),
a different linear programming algorithm (PFS, \cite{2020Obs.Oper.Strateg.Process.Syst.VIII...PrimeFocusSpectrograph}), and a
Metropolis algorithm based method called \texttt{Configure} (WEAVE, \cite{2022...OptimisationWEAVETarget}).

The design goal of \fiberassign differs from that of many of these algorithms. 
Several are built to maximize the number of science targets observed, or to balance the completeness of many concurrent programs, through a global or stochastic optimization over fibers and targets 
\citep[e.g.,][]{2012Mon.Not.R.Astron.Soc....FiberAssignmentNextgeneration}. 
The probabilistic algorithm adopted for 4MOST \citep{2020A&A...ProbabilisticFibretotargetAssignment}, for example, 
draws assignments from per-pair fiber-to-target probabilities, and characterizes the resulting selection function statistically 
through those probabilities. 
\fiberassign takes a different approach, and intentionally does not attempt to fully optimize the number of assigned targets. 
Its primary design goals are instead that assignment be deterministic and reproducible: 
given the same input targets, priorities, focal plane state, and observation time, it always returns the same assignment, 
and any tile assigned at any point in the survey can be regenerated exactly at a later date. 
This choice is driven by DESI's key science. 
Measuring galaxy clustering requires a precise model of the selection function imprinted by fiber assignment, 
which in practice is obtained by rerunning the assignment of the full survey many times on both data and mocks with re-randomized subpriorities \citep{2025J.Cosmol.Astropart.Phys....ProductionAlternateRealizations}.
A simple, priority-ordered algorithm whose every decision can be replayed makes this tractable, 
at the cost of some loss in the total number of targets assigned relative to a fully optimized solution.


These requirements motivate a fiber assignment algorithm that is deterministic and reproducible, 
flexible enough to accommodate an evolving focal plane, and fast enough to run immediately before each exposure. 
In this work we
introduce \fiberassign: the
core DESI software for assigning fibers to targets for observation. \fiberassign
is designed to determine which fiber should observe which
target based on information in the input target catalogs, an input
focal plane model, and a chosen tile center. \fiberassign generates its assignments
 ``on-the-fly''  during the previous exposure using the nightly focal
 plane model to ensure accurate positioner knowledge for assignment. The output of \fiberassign
 is fed to PlateMaker \citep{2023Astron.J....AstrometricCalibrationPerformance}, the fiber positioning software for DESI, 
 which determines what movements are necessary to position each fiber on its assigned target.

We structure this paper as follows. In Section \ref{sec:general_algo} we provide a general, survey-independent overview of the 
fiber assignment algorithm, starting with a description of the terminology used
throughout this paper. 
In Section \ref{sec:desi_algo} we outline some DESI-specific 
parameters of the fiber assignment algorithm used when implementing the \fiberassign software. Section \ref{sec:analysis}
is an analysis of the algorithm's performance over the course of the nominal five-year survey (Run 1a) completed in 2026.
We conclude by describing some pertinent implementation details in Section \ref{sec:implementation} before
a brief summary in Section \ref{sec:conclusion}.

\section{Description of the Algorithm} \label{sec:general_algo}

\subsection{Terminology Used}
While the \fiberassign \textit{algorithm} was initially designed to be survey independent, 
much of the terminology used is based on the design of the DESI survey, instrument, and
focal plane. In this section we will outline some of this terminology and how
it is used in the \fiberassign software.

\subsubsection{Focal Plane}\label{sec:focalplane}

\fiberassign takes as input a model of the focal plane.
The model needs to contain the center coordinate and allowed reach of each fiber positioner. 
For this purpose, \fiberassign assumes that,
like each DESI fiber positioner, the positioner has two arms that can rotate through two
separate allowed angular ranges. Internally, these two arms are referred to as the ``theta''
and ``phi'' arms, where the theta arm is connected to the focal plane and the phi arm
is connected to the end of the theta arm.
This model of the focal plane must also define disallowed
regions like petal boundaries or static obstructions. 
We refer to these disallowed regions collectively as keep-out zones. 
In DESI the static keep-out zones are the petal boundaries and the ten guide, focus, and alignment (GFA) cameras (see Appendix \ref{appendix:datamodel}).
A minimum buffer distance 
between a positioner and any other boundary (which may be another positioner or may
be one of these static obstacles) must be included. This buffer distance is used to avoid collisions
between two adjacent fiber positioners.

Additionally, the focal plane model needs to include subdivisions based on 
the DESI focal plane.
It is expected that the focal plane of the
instrument is arranged into ``petals,'' which are subdivisions of the focal plane. 
Note that for \fiberassign these petals need not \textit{actually} be shaped like a DESI petal, as long as the 
subdivision exists. \fiberassign also requires that each fiber be assigned to a specific slit
block, where a slitblock represents a sub-petal division. 
The slitblock coarsely encodes a fiber's position in a spectrograph in much the same way a petal coarsely encodes a fiber positioner's position
on a focal plane.
For example, the DESI focal plane has ten wedge-shaped petals of 500 fibers
each, where each petal feeds down to its own spectrograph. Each spectrograph has 20
slitblocks \citep{2022Astron.J....OverviewInstrumentationDark, 2023Astron.J....RoboticMultiobjectFocal}. 

In addition, \fiberassign requires fibers to be labeled either ``POS'' (positioner) or
``ETC'' (Exposure Time Calculator). POS fibers are the bulk of fibers
and are fibers expected to be used for science. ETC fibers
do not feed to the spectrograph instrument but instead feed to the sky monitor and the
associated ETC software, which
is used to determine when to terminate an exposure based on signal received. See
Section 5.7 of \cite{2023AJ...SurveyOperationsDark} for 
an in depth description of the DESI ETC. If any fiber positioners are inoperable for any reason, this must
be included in the focal plane model as well. We will refer to these inoperable fibers
as ``stuck'' fibers.

\begin{figure*}
\includegraphics[width=\textwidth]{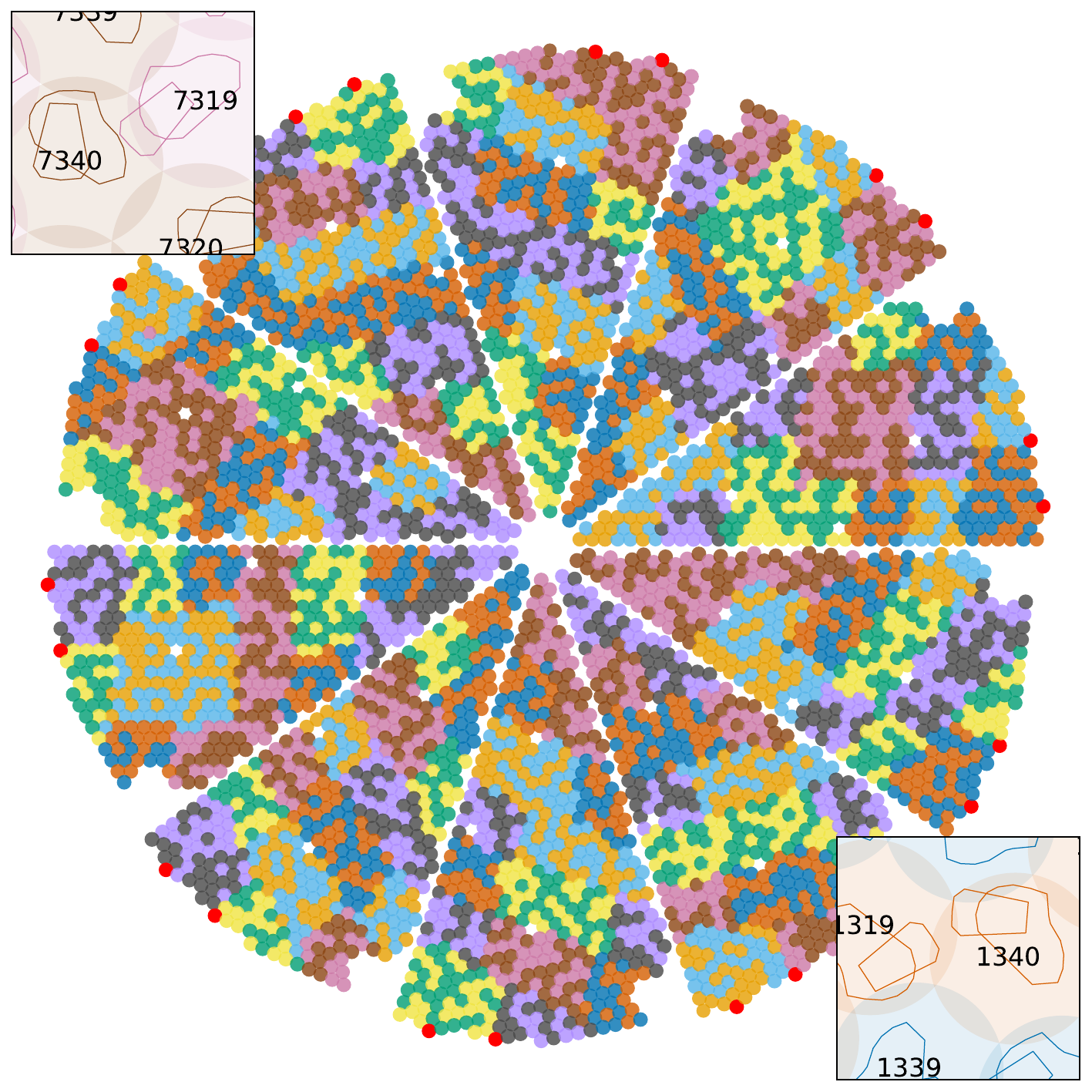}
\caption{The DESI focal plane, with each fiber color coded by which slitblock it feeds into. The DESI focal plane consists of ten petals, with twenty slitblocks on each petal. There are ten colors here,
so two slitblocks on each petal use the same color. Two fiber positioners on each petal, along the outside edge, are bright red and are the ETC positioners. These 20 positioners do not feed into the fiber slitblocks, and instead feed directly to the sky monitor (see Section 2.2.1 of \cite{2022Astron.J....OverviewInstrumentationDark} for more details).
Two insets show fiber positioners and their patrol regions, both with the potential for collisions. The smaller polygon is the outer $\phi$ arm, and the larger polygon is the inner $\theta$ arm that spins about the central axis of the positioner. The top left inset shows the potential for a phi-theta collision, where fiber 7340 could rotate clockwise and collide with 7319. The bottom right inset shows potential for a phi-phi collision, where a counter clockwise rotation of fiber 1340 would cause a collision with fiber 1319. 
\label{fig:focal_plane}}
\end{figure*}

The DESI focal plane is depicted in Figure \ref{fig:focal_plane}. The figure shows the petal
divisions, with each of the ten DESI petals being roughly triangular in shape and meeting
at the center of the focal plane. Each petal has 500 fibers that are colored by which 
slitblock they belong to. Note that there are twenty slitblocks per petal but only
ten colors; slitblocks are generally close to contiguous so two slitblocks of the same
color can be disambiguated by their spatial separation. The two bright red fibers along
the outer edge of each petal are the 20 ETC positioners. Two inset panels zoom
in on the positioners in two separate regions of the focal plane. Both panels focus on a positioner,
showing the theta and phi arms of the positioner. The circle around the positioner is the
accessible region to the fiber, referred to as the patrol region. On the DESI focal 
plane there are two potential collisions: between two phi arms and between a phi and a theta arm.
The top left panel shows a potential phi-theta collision: if fiber 7340 rotates clockwise its
theta arm would collide with fiber 7319's phi arm. The bottom right panel shows a potential
phi-phi collision between fiber 1340 and 1319 that would be caused by a counter clockwise rotation 
of fiber 1340.

\subsubsection{Targets} \label{sec:targets}
In this work we refer to ``targets'', which can broadly be understood as any
location on the sky for which we would like to acquire an exposure. As an example, these
locations can be galaxies or stars for science goals or blank sky and standard stars for calibration.
\fiberassign itself
 categorizes targets as five possible types: SCIENCE, STANDARD, SKY, SUPPSKY 
(supplemental skies) and SAFE. 
SCIENCE targets are objects used for any DESI science goals. 
A STANDARD target is a star
used for flux-calibrating the exposure. SKY and SUPPSKY are locations on the sky
known to be free of other objects, which 
can safely be used to acquire spectra of the sky's atmospheric emission. Internally, SKY and
SUPPSKY targets are both considered sky targets but are determined using two different catalogs
in the DESI pipeline.
SAFE targets are used to denote
locations on the sky that \fiberassign should use to safely place fibers when nothing of use
can be assigned. They are not
good for SKY spectra, but are SAFE because they are away from bright objects that might 
saturate the detector.

The SKY, SUPPSKY,
and STANDARD target classes will be referred to as ``calibration targets''
and are used when processing the taken exposure. \fiberassign has an optional
tunable input of how many of these targets to assign per petal and per slitblock.
These two settings are not mutually exclusive. 
If passed, \fiberassign will attempt to assign as many of each target type as possible
up to the input without exceeding it. 
In the absence of calibration requirements
\fiberassign will try to assign as many of those target classes as possible
with a small caveat detailed in Section \ref{sec:force_assign}.

\fiberassign target-types are not mutually exclusive, and it is not uncommon for 
some targets that are labeled STANDARD to also be considered SCIENCE targets for stellar
science. However, \fiberassign \textbf{does} require that every single input target belong
to \textbf{at least one} of these classes. \fiberassign also requires that each target
be uniquely identified by a TARGETID, and strictly enforces that there are no duplicate
targets through this value.

We also refer in this work to a ``tile.'' A tile in the context of \fiberassign is a full 
time and space description of the focal plane. 
It is a single pointing of the telescope,
defined by the celestial right ascension and declination of the center of the focal plane, 
and is associated with three dates: a run date, which selects the focal
plane state, a planning date, which is the date assumed used by 
\fiberassign to compute the field rotation and the related focal plane coordinates (\texttt{FIBERASSIGN\_X}, \texttt{FIBERASSIGN\_Y}). 
Note that this date, while referred to by \fiberassign as the ``observation date'', is distinct from the true observation date used by 
Platemaker at the time of observation to convert celestial coordinates to a more accurate field rotation and 
focal plane coordinates (\texttt{FIBER\_X}, \texttt{FIBER\_Y}) used during the observation.

\subsubsection{Coordinates} \label{sec:coordinate}

\fiberassign operates on fiber and target positions in (x, y) coordinates in the focal plane. 
The core algorithm will assign targets to fibers and vice versa based 
solely on these two-dimensional positions. Typically, the celestial coordinates are given as 
right ascension ($\alpha$) and declination ($\delta$). 

\texttt{desimeter}\footnote{\url{https://github.com/desihub/desimeter}} provides helper functions that 
transform the celestial coordinates to the required focal plane (x, y) coordinates, assuming the DESI focal plane. 
The DESI (x, y) focal plane coordinate system is referred to as the ``CS5'' coordinate system
and defines positive $x$ as pointing towards the sky west direction while positive $y$ points
towards the sky north direction.
In DESI the focal plane is slightly curved, so the (x, y) coordinates 
lie along the curved surface of this focal plane. \fiberassign accounts for such issues in its coordinate conversion.
The DESI CS5 coordinates are outlined in more detail in \cite{2023Astron.J....RoboticMultiobjectFocal} (Figure 10) and \cite{2023Astron.J....AstrometricCalibrationPerformance}.

\subsection{Problem Definition and Inputs}
Using the defined terminology, we refer to the ``fiber assignment problem'': given a 
set of potential targets and a tile (or a list of tiles), which fiber gets assigned to which target
(if any)? This is the core task that \fiberassign is designed to solve.



In order to be able to solve this problem it is necessary to assign to each
target a priority value which defines the value of assigning a fiber to that
target. In DESI, we assign the priority value by DESI target-type, where every target of a
given type (for example, every unobserved quasar) gets the same priority value. 
\fiberassign also takes in an additional variable defining how
many \textit{more} observations are requested of a target, which is used both to disambiguate
targets but also to determine when a target should be assigned. Targets with no more
requested observations are assigned last. 

In cases where a fiber
can reach two targets of the same priority value, and which have the same number
of remaining observations, we need a deterministic way to disambiguate
between the targets. To remedy this situation, \fiberassign also requires a subpriority value.
This value is nominally set in DESI as a random uniform number between zero and one. In
principle any value is allowed, but values that do not lie between zero and one would
have the effect of changing the priority ordering of input targets, as both the priority 
and number of remaining observations are both integers. 

Using these three values (the priority, subpriority, and number of remaining observations), 
every target has an internal \fiberassign \textit{full priority}
given by
\begin{equation} \label{eq:priority}
    P_{f} = 100 * P_{in} +  N_{remain} + S,
\end{equation}
where $P_{in}$ is the input priority, $S$ is the subpriority, and $N_{remain}$ is the number of
remaining requested observations for a target. In DESI, most targets have 1 requested observation, with
some targets requesting 4 and only rarely numbers above that.
There is no upper bound on priorities, and priorities are allowed to be negative.
A target with a higher full priority will be preferred over a target with a lower full priority 
value. In practice negative values are used for calibration targets, which are assigned separately
from science targets. 

\fiberassign has both single tile and multiple tile operating modes. Single tile
mode assigns each tile independently of any other tile that might be assigned.
\fiberassign's multitile mode performs
additional optimization steps that optimize assignments across overlapping tiles, 
assigning all input tiles in one function call. For clarity, the following sections
describe \fiberassign operating in single tile mode as it is used in DESI.
We reserve a more in depth discussion of the differences for Appendix \ref{app:multitile}.
Note that multitile mode is enable automatically whenever more than one tile is passed to 
\fiberassign, so all mocks and reruns of \fiberassign mus explicitly disable multitile mode
or assign tiles one at a time.

A summary table of the minimum inputs to \fiberassign is given in Table \ref{table:finputs}. The table
is organized by which category each input falls into, with categories linked to the sections that
explain those inputs in more detail. For the tunable parameters, the DESI default values are included
for comparison. Target type is generally not passed in directly to \fiberassign, instead the DESI
frontend code derives it from a 
variety of DESI targeting columns (this procedure will be explained in more detail in Section \ref{sec:targ_and_prior}),
but regardless of input form some value indicating target type is required. 

Sections \ref{sec:free_assign} and \ref{sec:force_assign}
describe individual steps of the algorithm assuming general target lists
and parameters. In Section \ref{sec:full} we outline the full algorithm from 
start to finish, which repeats some of these steps for different target-types
and subsets of the full target list to generate the full fiber assignment.

\begin{deluxetable*}{c|lp{7cm}c}[ht!]
\tablecaption{Summary of required and optional inputs to \fiberassign. A double line delineates the required (Focal Plane Model, Target Catalog and Tiles) input from the optional (Calibration Goals/Requirements). The default DESI values for any tunable parameters is included in the last column.  The section number next to the category is the section where those requirements are outlined in more detail. The focal plane model and target catalog sections are catalogs. The focal plane model is expected to include one row for every positioner, except for the \texttt{margin} requirement, which is set globally for
all positioners. The target catalog is expected to have one row for every assignable target of any type. The target type could be an input column, but in DESI it is derived from a combination of DESI targeting columns. In either case, some indicator of target type is necessary as an input.
DESI runs \fiberassign on a single tile at a time, but if one inputs multiple tiles as a catalog (with the data model described by the tile section of the table) it will automatically enable multitile mode (See Appendix \ref{app:multitile} for details). Calibration goals are not a catalog and are globally set variables for a given run of \fiberassign. \label{table:finputs}}
\tablehead{
\colhead{Category} & \colhead{Name} & \colhead{Description} & \colhead{Default DESI Value}
}
\startdata
\multirow{11}{*}{Focal Plane Model (\ref{sec:focalplane})} &  \texttt{LOCATION} & Unique identifying positioner ID &   \\
                                   &  \texttt{DEVICE\_TYPE} & What type of positioner this is &   \\
                                   &  \texttt{PETAL} & Which petal this positioner belongs to &   \\
                                   &  \texttt{SLITBLOCK} & Which slitblock this positioner belongs to &  \\
                                   &  \texttt{OFFSET\_X} & Focal plane x coordinate of positioner center &  \\
                                   &  \texttt{OFFSET\_Y} & Focal plane y coordinate of positioner center &  \\
                                   &  \texttt{LENGTH\_R1} & Length of the theta arm of a positioner, in mm &  \\
                                   &  \texttt{LENGTH\_R2} & Length of the phi arm of a positioner, in mm &  \\
                                   &  \texttt{THETA\_\{MIN,MAX\}} & Allowed angular range of the theta arm, in radians  &  \\
                                   &  \texttt{PHI\_\{MIN,MAX\}} & Allowed angular range of the phi arm, in radians  &  \\
                                   &  \texttt{margin} & Buffer in mm to leave between a positioner and another object (another positioner, petal boundary, or a GFA) for anti-collision&  \\
                                   \hline
\multirow{7}{*}{Target Catalog (\ref{sec:targets})}    &  \texttt{TARGETID}  & Unique identifying TARGETID &   \\
                                   &  \texttt{TARGET\_RA} & Right Ascension coordinate of the target &   \\
                                   &  \texttt{TARGET\_DEC} & Declination coordinate of the target &   \\
                                   &  \texttt{PRIORITY} & Target priority, $P_{in}$ &   \\
                                   &  \texttt{SUBPRIORITY} & Target subpriority, $S$ &   \\
                                   &  \texttt{NOBS\_MORE} & Remaining number of requested observations, $N_{remain}$ &   \\
                                   &  Target Type & The type of target (SKY, SUPPSKY, STANDARD, SAFE) &   \\
                                   \hline
\multirow{3}{*}{Tile(s) (\ref{sec:targets})}           &  \texttt{TILEID}  & Unique identifying TILEID &   \\
                                   &  \texttt{TILE\_RA} & Right Ascension coordinate of center of the tile &   \\
                                   &  \texttt{TILE\_DEC} & Declination coordinate of center of the tile &   \\
                                   &  \texttt{OBSDATE} & Planning date used by \fiberassign for coordinate conversions &   \\
                                   &  \texttt{RUNDATE} & The focal plane state reference date &   \\
                                   \hline \hline
\multirow{3}{*}{Calibration Goals/Requirements (\ref{sec:targets})} &  \texttt{standards\_per\_petal}  & Number of STANDARD  to assign per petal & 10   \\
                                          &  \texttt{sky\_per\_petal}   & Number of SKY  to assign per petal & 40  \\
                                          &  \texttt{sky\_per\_slitblock}  & Number of SKY  to assign per slitblock & 1  \\
                                         \hline
\enddata
\end{deluxetable*}

\subsection{Free Assignment of Available Fibers} \label{sec:free_assign}
To solve the fiber assignment problem we use a straightforward priority based assignment
algorithm.
We start by computing the \fiberassign full priority
given by Eq.~\ref{eq:priority} for all targets observable by a tile. The set of targets is ordered
by full priority, from largest to smallest. Each target is associated with a list of
fibers that have the ability to reach that target, and for efficiency we drop any targets
that cannot be accessed by any fibers (which may occur if a target is near an exclusion zone). 

To assign fibers to targets, we proceed down the list of targets from highest to lowest
priority, assigning to the target the nearest positioner as long as:
\begin{enumerate}
    \item This positioner is not already assigned to a target.
    \item Assigning this positioner to this target does not collide with an already assigned fiber or a keep-out zone.
    \item Assigning this positioner does not exceed any calibration target requirements.
\end{enumerate}

Generally this step assigns many but not all positioners to targets. Some positioners may
have no targets available, in which case the positioner is left unassigned
at the end of this step (but it is important to note it may be assigned in a later
step). Some positioners also have only a few targets available, and those targets are either 
assigned to a neighboring positioner or those targets are unassignable because doing so would
cause a collision, in which case that positioner
will also be left unassigned. \fiberassign checks for collisions by calculating the required theta
and phi positions of the positioner to reach a given target and checking the positioners final 
polygon against potential collisions (e.g. boundaries, other positioners, GFAS).

This algorithm can be described as greedy:
at each step of the list iteration it assigns the most immediately
optimistic choice, that is, the highest priority target to the \textit{nearest} positioner. We make this distinction explicit here
to emphasize the decision on how fibers are assigned targets. An example of a slightly less greedy algorithm
is one that would include a heuristic to determine if assigning one high priority target to a positioner blocks two lower
targets from being assigned to two positioners that might have a higher combined priority. This version would
be less greedy as it attempts to increase its total priority beyond the current scheme. Note
that this greedy algorithm does not, in general, maximize the total priority of the entire
assignment.

\subsection{Force Assignment of Calibration Targets to Fibers} \label{sec:force_assign}
The free assignment process only selects
fiber assignments based on priority value. When we require a certain number of 
calibration targets, namely STANDARD or SKY (SUPPSKY being considered as SKY), the greedy priority-first
assignment may not have met these requirements. 

In order to fulfill these requirements we reassign some positioners, removing their original
assignment and assigning a new target to a positioner. For each calibration target-type we consider the list of targets to be 
force-assigned, and generate the associated list of positioners for which
those targets are available. We then order this list of positioners from lowest
to highest priority of the targets already assigned to each positioner, considering only
positioners that have SCIENCE only targets assigned. We
iterate over this list as long as the required number of the current calibration target remains unmet. 
If both slitblock and petal requirements are input, slitblock 
requirements are checked first, as the smaller subdivision makes those more restrictive.
For each positioner, we remove (or ``bump'') the already assigned target and assign a new target as long
as the following two conditions are true:
\begin{enumerate}
    \item There is at least one calibration target accessible to this positioner, when considering the keep-out zones of the already assigned surrounding positioners.
    \item Assigning the new target to this positioner would help fulfill any of the currently unfulfilled requirements, without going over.
\end{enumerate}

In some cases it is possible that there are multiple calibration targets accessible to the considered 
positioner, in which case 
we assign the highest priority accessible target to that positioner.

\subsection{Full Algorithm} \label{sec:full}

Given the constituent steps we can now write down the full algorithm. We start by determining
the target-type of each target. The positions of those targets in ($\alpha$, $\delta$)
are converted to the curved focal plane (x, y) coordinates 
given the focal plane model for the given tile (if necessary), and all subsequent steps are performed
in (x, y) coordinates. This coordinate conversion uses the time of observation to perform parallax and proper motion corrections
and atmospheric distortion correction (the latter performed at the estimated hour angle and declination of the middle 
of the exposure).

We then proceed through the following steps:
\begin{enumerate}
    \item Check the position of stuck fibers and if any serendipitously land on an acceptable SKY location generate an on-the-fly TARGETID indicating as such.\footnote{These are unique TARGETIDs that are not linked to a specific target, but encode the on-sky location of the fiber and its ``stuck'' status, see 3.3.2 of \cite{2023AJ...TargetselectionPipelineDark}.} Count these targets when checking if we meet the required number of SKY calibration targets. 
    \item Compute the full priority of all targets using Eq.~\ref{eq:priority}.
    \item Assign SCIENCE targets that have $N_{remain} > 0$ to all available positioners.
    \item Assign STANDARD targets to all remaining available positioners, considering the per petal goal.
    \item Assign SKY targets to all remaining available positioners, considering the per slitblock goal.
    \item Assign SKY targets to all remaining available positioners, considering the per petal goal.
    \item Assign SUPPSKY targets to all remaining available positioners, considering the per slitblock goal.
    \item Assign SUPPSKY targets to all remaining available positioners, considering the per petal goal.
    \item Force assign STANDARD targets, if necessary to meet requirements
    \item Force assign SKY targets, if necessary to meet requirements
    \item Force assign SUPPSKY targets, if necessary to meet requirements
    \item Assign SCIENCE targets, allowing $N_{remain} == 0$, to all remaining available positioners.
    \item Assign STANDARD targets, with no limit, to all remaining available positioners.
    \item Assign SKY targets, with no limit, to all remaining available positioners.
    \item Assign SUPPSKY targets, with no limit, to all remaining available positioners.
    \item Assign SAFE targets to all remaining available positioners.
    \item Assign SKY targets to available ETC positioners with no limit.
    \item Assign SUPPSKY targets to available ETC positioners  with no limit.
    \item Assign SAFE targets to available ETC positioners.
    
\end{enumerate}

\begin{figure}
\plotone{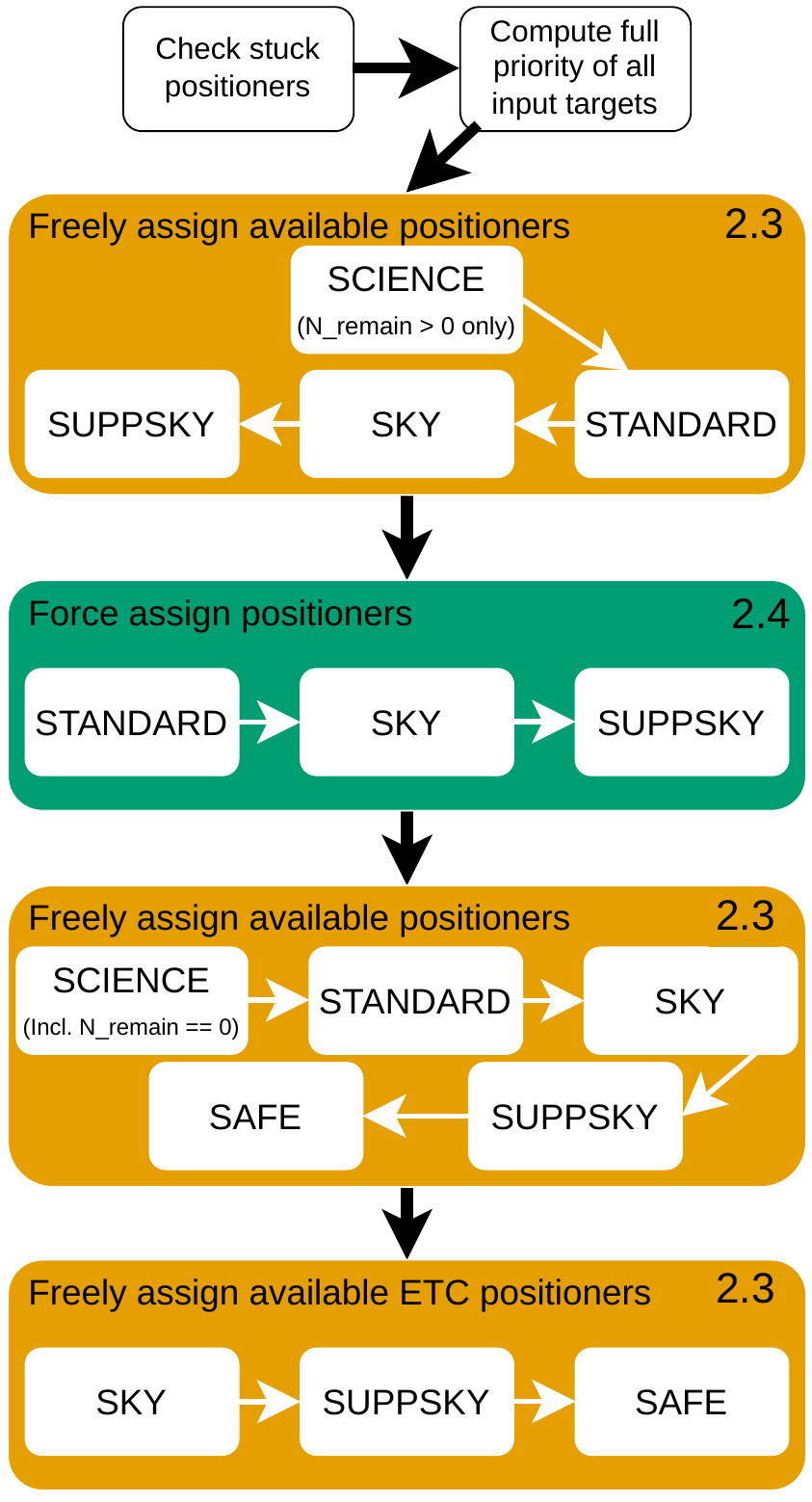}
\caption{A flowchart visually encoding the steps of Section \ref{sec:full}. The flow starts at the top and moves towards the bottom. 
Inside each step the flow of target-type assignment flows clockwise starting at the top left, for example, the second block from top means that 
SCIENCE targets (excluding $N_{remain} = 0$) are freely assigned first, followed by STANDARDs, then SKY, then SUPPSKY. When appropriate, STANDARD, SKY and SUPPSKY assignment considers any required numbers of calibration targets. Steps are color coded by which section they correspond to algorithmically, in addition to the section number being enumerated in the corner of the block.
\label{fig:flowchart}}
\end{figure}

Steps 17--19 are the only steps that specifically assign to ETC positioners, all other steps
assign to POS positioners. We would also like to note that the first time SCIENCE targets are assigned, in Step 3, we disallow all targets that
have $N_{remain} = 0$ with the goal of assigning targets that are not complete first. We relax this requirement in step
12, where any free positioners are now allowed to be assigned to these targets.

The steps of this section are laid out visually in the flow chart of Figure \ref{fig:flowchart}.
Flow proceeds from top to bottom in terms of sub-algorithm, and clockwise from top left in terms of target-type assignment
within that algorithm. For example, steps 3--8 are encoded in the single block on the second row. Blocks are color
coded by which section they correlate with, with the section number additionally enumerated in the corner of the block.

\subsection{Outputs}

\begin{deluxetable*}{lccp{\tabwidth}}
\tablecaption{Data model for the raw output of \fiberassign, before any catalog postprocessing. Where relevant, the DESI specific value ranges are noted. In practice the output of these rows would depend on the instrument configuration input to \fiberassign. \fiberassign outputs two versions of this table: one including all rows for all \textit{assigned} targets, which will have the same length as the total number of positioners, and one that includes only the first three rows (\texttt{TARGETID}, \texttt{LOCATION}, \texttt{FIBER}) for all \textit{possible} assignments. \label{table:fassign}}
\tablehead{
\colhead{Name} & \colhead{Type} & \colhead{Units} & \colhead{Description}
}
\startdata
\texttt{TARGETID}                & int64   &         & Unique target ID \\
\texttt{LOCATION}                & int32   &         & Location on the focal plane (In DESI: \texttt{PETAL\_LOC}$\times$1000 + \texttt{DEVICE\_LOC}) \\
\texttt{FIBER}                   & int32   &         & Fiber ID on the CCDs (In DESI: [0--4999]) \\
\texttt{PETAL\_LOC}              & int16   &         & Petal location (In DESI: [0--9]) \\
\texttt{DEVICE\_LOC}             & int32   &         & Device location on focal plane (In DESI: [0--523]) \\
\texttt{DEVICE\_TYPE}            & char[3] &         & Device type (POS or ETC) \\
\texttt{LAMBDA\_REF}             & float32 & \AA     & Requested wavelength at which targets should be centered on fibers \\
\texttt{FA\_TARGET}              & int64   &         & Targeting bit internally used by \fiberassign (in DESI, a copy of \texttt{DESI\_TARGET}) \\
\texttt{FA\_TYPE}                & uint8   &         & Bitmask of \fiberassign target-type (1 = SCIENCE, 2 = STANDARD, 4 = SKY, 8 = SAFE, 16 = SUPPSKY) \\
\texttt{FIBERASSIGN\_X}          & float32 & mm      & Target's calculated CS5 X location used by \fiberassign. \\
\texttt{FIBERASSIGN\_Y}          & float32 & mm      & Target's calculated CS5 Y location used by \fiberassign. \\
\enddata
\end{deluxetable*}

\fiberassign's raw output is, at basic level, a linking between a positioner and a target. The positioners 
are delineated by their unique location on the focal plane while targets are disambiguated by their
unique TARGETID. \fiberassign includes as part of its output some of the internal values used by its processing, including the 
\fiberassign target-type (SCIENCE, STANDARD, SKY, SUPPSKY) for a given target and the \fiberassign (x, y) coordinates.

Targets input to \fiberassign fall into three categories: assigned targets, targets with at least one potential
assignment, and targets with no possible assignments. A target
is considered as having a potential assignment if it lies within the patrol radius of at least
one positioner and assigning a positioner to that target would not cause a collision with a static
keep-out zone\footnote{Note that the potential assignment calculation does not consider adjacent positioners unless
one of them is stuck and thus immovable.}.
The assigned targets are a subset of targets with at least one potential assignment. 
Targets in the third category, with no possible assignments, are not included in the \textit{output} of
\fiberassign.

Table \ref{table:fassign} describes the data model of the \fiberassign output, which comes
in three tables roughly corresponding to the three categories of target. All \textit{assigned}
targets receive all columns detailed in the table, representing a mapping between an assigned positioner
and a target and including some internal target details. The set of all potential positioner/target
pairs is a table of only
the first three columns: \texttt{TARGETID}, \texttt{LOCATION} and \texttt{FIBER}. The set of 
all targets that have \textit{at least one} potential assignment makes up the third
output table of \fiberassign and includes the \texttt{TARGETID}, \texttt{FA\_TARGET}, \texttt{FA\_TYPE} columns.

The \fiberassign output tables are saved to a FITS \citep{2010A&A...DefinitionFlexibleImage} file with multiple HDUs.
In DESI we post-process this FITS file, and concatenate some input
target catalog data to the \fiberassign output. For example, we add DESI specific targeting information to the table of 
assigned positioners for each assigned target.
In Appendix \ref{appendix:datamodel} we provide the full data model of all 5 HDUs in the output FITS file
generated by \fiberassign for the DESI assignments, where some columns are a subset outlined here and the remainder
are included from DESI targeting catalogs.

The output FITS file is passed to PlateMaker after assignment. PlateMaker uses the mapping between 
fiber positioner locations and the chosen targets to determine which movements are necessary to center
the target in the fiber. For this purpose it requires the \texttt{PETAL\_LOC}, \texttt{DEVICE\_LOC} columns output
from fiberassign (which assign a target to a given fiber positioner), 
plus the \texttt{TARGET\_RA}, \texttt{TARGET\_DEC}, \texttt{TARGET\_RA\_IVAR}, \texttt{TARGET\_DEC\_IVAR}, 
\texttt{PLATE\_RA}, \texttt{PLATE\_DEC}, \texttt{PMRA\_RA}, \texttt{PMRA\_DEC}, \texttt{PMRARA\_IVAR}, and \texttt{PMRADEC\_IVAR}
columns associated with that target and propagated from the input DESI targeting catalogs.\footnote{These columns are documented in Appendix \ref{appendix:datamodel}.} 
Note that PlateMaker does not use the \texttt{FIBERASSIGN\_X} or \texttt{FIBERASSIGN\_Y} columns to determine
the position of the target on the focal plane. Platemaker performs its own coordinate conversion for 
calculating positioner movements.

\section{DESI Specifics} \label{sec:desi_algo}
\subsection{Targets and Priorities}\label{sec:targ_and_prior}
DESI's target selection pipeline is outlined in \cite{2023AJ...TargetselectionPipelineDark},
but we provide a summary of components relevant to \fiberassign here. Where
appropriate, we also include references to the defining target selection pipelines for 
each of DESI's target classes. 

DESI's targeting 
pipeline includes identifying science targets with a bit mask indicating what method and what
survey identified a target, and what that target is predicted to be. 
Quasar (QSO ,\cite{2022Mon.Not.R.Astron.Soc....AngularClusteringProperties}),
Emission Line Galaxy (ELGs, \cite{2023Astron.J....TargetSelectionValidation}),
Luminous Red Galaxy (LRGs, \cite{2023Astron.J....TargetSelectionValidationa}), Bright Galaxy Survey (BGS, \cite{2023Astron.J....DESIBrightGalaxy}) and Milky Way Survey (MWS, \cite{2023Astrophys.J....OverviewDESIMilky}) targets 
all have corresponding bits that indicate to the DESI pipeline what selection was used to 
identify a given target. BGS and MWS targets have additional target specific bit masks that encode the specific
selection method that further subdivides the parent target class.
ELGs are split into three types based on priority. 
In DESI Run 1b we added targeting bits for an additional
extension set of LRGs (denoted LGE) as well as additional sub classes of MWS targets. Note
that these bits are not exclusive and targets can have multiple different targeting bits
if they were selected by multiple different algorithms.

DESI also splits tile definitions by their observing conditions, defining three conditions:
\backup, \bright~and \dark.
Section 5.3 of \cite{2023AJ...SurveyOperationsDark} defines when each tile is observed in terms of
\textit{survey speed}, a ratio incorporating effective exposure time and current observing conditions. 
\dark~tiles are observed when survey speed is 
greater than 0.4, and \bright~is observed below that as long as survey speed is above 0.08. \backup~
tiles fill out the remaining time.
See \cite{2016arXive-prints...DESIExperimentParta} for details on the decisions that assign
each target-type to its requisite observing condition and tile type. 
\fiberassign does not use any knowledge of DESI target-type,
and these targets are all compressed into the \fiberassign SCIENCE target-type. We instead use the
full priority value to differentiate between targets, ensuring that different targets are
assigned with different frequency as necessary for that survey type. 

Each SCIENCE target-type receives a priority value related to its sample characteristics and
observational requirements. Some targets have priority that evolves in time, for example,
confirmed Lyman-$\alpha$ quasars request more than one observation. After their first observation
they receive a priority lower than unobserved \texttt{QSO} targets, but above unobserved
targets of other classes, to ensure that they are re-observed where possible
but not in favor of observing a new unobserved quasar. See Table \ref{table:priority}
for a comparison of where this priority falls relative to other unobserved, targets.
Most targets request only a single
observation; when a target is ``done'' its priority is dropped to close to zero.

A target's state is only updated when it receives a good observation. 
If the spectrum failed fiber-level or petal-level quality assurance, or that no data were obtained for that fiber, the observation is discarded for the purposes of target tracking: the target's priority and 
$N_{\rm remain}$ are left unchanged, and \fiberassign treats it on subsequent tiles exactly as it would a target that had never been assigned. 
All other observations count towards $N_{\rm remain}$. 
The evolution of these priorities is handled in \texttt{desitarget}, and the operational scheme is outlined in Section 6 of \cite{2023AJ...SurveyOperationsDark}; see their Section 6.3.1 for the definition of a good observation.

For most
DESI science targets the targets observable in each observing condition are exclusive, in other words,
targets identified as required \dark~tile conditions are not observed in \bright~tiles. 
In exception to this, some calibration and \texttt{MWS} targets \textit{do} span multiple observing conditions, while
some targets are targeted by multiple pipelines in different observing conditions (for example,
a single target may be targeted as an \texttt{BGS} in \bright~ conditions and a \texttt{QSO} in \dark~
conditions). In these cases, the target will receive the priority on a given tile corresponding
to the observing conditions of the tile. The aforementioned example target would receive
\texttt{BGS} priority on the \bright~ tiles and \texttt{QSO} priority on the \dark~ tiles. 
For these multi program targets, observations only affect the requirements of the program that 
the observation matches. If a target requesting $1$ observations as its \bright~ target and 
$4$ as its \dark~ target
is observed on a \dark~ exposure, then after that exposure it would still target $1$ \bright~
exposure (but only need 3 more \dark~ exposures).

In addition to the main survey science targets, \texttt{desitarget}, and by extension \fiberassign,
supports additional classes of science targets, like ``secondary'' targets and targets of opportunity.
Secondary targets encompass a wide variety of targets where the core distinction from ``primary''
targets is that they explore science cases outside of the core DESI science goals. Secondary
targets all receive priorities depending on the secondary program that targeted 
that target.
Targets
of opportunity (ToOs) are rare, and often transient objects for which it would be worthwhile to
acquire a spectrum. The DESI transient program, which identifies and processes ToOs to observe,
is outline in \cite{2026Astrophys.J.Suppl.Ser....DESITransientsSurvey}.
These targets generally receive the lowest possible ``unfinished'' priority,
ensuring that if a fiber can be assigned to these targets without bumping science targets
then it will. There is the caveat that this means these targets will also be the first
to be bumped in favor of STANDARD or SKY targets, if necessary and possible. In extraordinarily rare
circumstances, some ToOs can receive a ``high'' priority, which is the
highest priority in all of DESI and guarantees that these targets will receive a fiber
in \fiberassign, if possible after considering keep-out zones.

A representative sample of the core DESI primary target priorities for both Run 1a and Run 1b,
as well as a few secondary priorities and the ToO priorities, are reported in Table \ref{table:priority}. Targets are split by whether they are observed on \dark~or \bright~(or both) 
tiles, with secondary targets at the end with their observational parameter specified. There are
many MWS Run 1b targets with varying priorities, and we include only one as a representative
example of its relative priority.\footnote{The entire list of priorities is outlined in the targetmask yaml file: \url{https://github.com/desihub/desitarget/blob/main/py/desitarget/data/targetmask.yaml}.}

\begin{deluxetable}{l||l||l}
\tablecaption{Table of target priorities in DESI Run 1a and Run 1b. Targets are grouped by observing program, and ordered by priority within each group. This table includes all main parent classes for the \dark~and \bright~time surveys, with the exception of the MWS targets, for which only a smaller representative sample is included. Some additional secondary target and the target of opportunity priorities are also included. See the main text for a description of acronyms. Generally, Run 1a targets are allowed to appear on Run 1b tiles, but Run 1b targets are not allowed to appear on Run 1a tiles. Run 1b only targets are denoted with an asterisk in the target name. \label{table:priority}}
\tablehead{
\colhead{Target Name} & \colhead{Priority} & \colhead{Notes}
}
\startdata
\multicolumn{3}{c}{Main \dark~targets}                        \\ \hline
\texttt{QSO}                   & 3400     &                                \\
\texttt{LYA\_QSO}              & 3350     & Reobservation of Ly$\alpha$ QSOs  \\
\texttt{LGE*}                  & 3210     &                                \\ 
\texttt{LRG}                   & 3200     &                                \\
\texttt{ELG\_HIP}              & 3200     & Higher priority ELG targets      \\
\texttt{ELG\_LOP}              & 3100     & Default priority ELG targets       \\
\texttt{ELG\_VLO}              & 3000     & Lower priority ELG targets  \\ \hline
\multicolumn{3}{c}{Representative \dark~secondary targets}         \\ \hline
\texttt{STRONG\_LENS}          & 4000      & Gravitational lenses          \\
\texttt{QSO\_RED}              & 3400      & Dust reddened quasars             \\ \hline
\multicolumn{3}{c}{Main \bright~targets}                      \\ \hline
\texttt{MWS\_WD}               & 2998     & White Dwarf targets            \\
\texttt{BGS\_BRIGHT}           & 2100     &                                \\
\texttt{BGS\_FAINT}            & 2000     &                                \\
\texttt{MWS\_STREAM\_PM2*}     & 1680     & Representative stream target   \\
\texttt{MWS\_BROAD}            & 1400     & General stars                  \\ \hline
\multicolumn{3}{c}{Representative \bright~secondary targets}       \\ \hline
\texttt{DWF\_BRIGHT\_HI}      & 1990      & Bright dwarves                 \\ \hline
\multicolumn{3}{c}{Representative \backup~targets}                      \\ \hline
\texttt{BACKUP\_DIB}           & 45     &  Diffuse interstellar bands      \\
\texttt{BACKUP\_GIANT}         & 35     & Giant candidates                 \\
\texttt{BACKUP\_BRIGHT}        & 30     & Bright Gaia backups              \\
\texttt{BACKUP\_FAINT}         & 20     & Faint Gaia backups               \\ \hline
\multicolumn{3}{c}{All tile targets}                                       \\ \hline
\texttt{TOO\_HIP}              & 9500     & High priority ToOs             \\
\texttt{TOO\_LOP}              & 950      & Low priority ToOs              \\ \hline
\enddata
\end{deluxetable}

\subsection{Skies and Supplemental Skies}
Section 4.4 of \cite{2023AJ...TargetselectionPipelineDark} describes in detail the algorithm
for selecting both SKY and SUPPSKY targets in DESI, but some details on the difference
between the two is presented here.

The main SKY targets are generated using the Legacy Survey imaging \citep{2019Astron.J....OverviewDESILegacy}. Most
tiles have SKY targets that are generated using the Legacy Survey DR9, but some additional
tiles in Run 1b lies outside the DR9 coverage area and instead use DR11 imaging, which covers
a larger area. The Legacy 
Survey pipeline, \texttt{legacypipe}, processes data in ``blobs.'' \texttt{desitarget} adapts
these blobs to pixel maps indicating detection of a source or not. These detection maps
are dilated and post processed to generate sky locations that are at least some minimum
distance away from the nearest detected source, given an input requested density of sky
targets. DESI SKY targets were generated on a grid using a requested density of 18,000 deg$^{-2}$. 
After this step, \texttt{desitarget} determines estimated photometry for the assigned
SKY locations from the Legacy Survey imagining and sets any location that falls outside the imaging
area as a BAD\_SKY. 
These locations are typically ones missing from the Legacy Survey imaging rather than
actually having no flux. 

Supplemental Sky targets (SUPPSKY) are necessary because some tiles are either not fully inside 
the Legacy Survey data release area, or otherwise have no detected Legacy Survey SKY targets.
SUPPSKY locations are determined by generating random locations corresponding to the requested
18,000 deg$^{-2}$. Each location is then checked, and any that are within 2$^{\prime\prime}$ of any
detected \textit{Gaia} sources are removed as valid SUPPSKY locations while the rest are kept.

\subsection{Fiber Assignment Parameters}
In DESI, for optimal data processing, we require where possible the inclusion
of calibration targets (both SKY and STANDARD) in each assigned tile. We request
40 SKY fibers per petal and one SKY fiber per slitblock of 25 fibers
to provide enough data to accurately
model the sky emission of a given exposure. The slitblock request 
is not always possible due to input SKY locations. 
For STANDARDs, we request ten standard stars on each petal 
where possible to ensure accurate flux calibration. 
DESI has 20 ETC fibers on its focal plane, 
and 5000 POS fibers, split into ten petals (and ten spectrographs).

Although \fiberassign is written to allow multiple tiles to be assigned and optimized over
simultaneously, for Run 1a and Run 1b of DESI we assign each tile individually. Each night
every tile is designed ``on the fly,'' during the previous exposure. The 
tile to be observed is picked by the DESI Next Field Selector (NFS), and we restrict
each night to a set of entirely non-overlapping tiles. This restriction means 
that assigned and observed targets can be processed and their current state
correctly tracked so that \fiberassign's
internal priority calculation is correct for each tile.

The focal plane state for each night is tracked by \texttt{desimodel}. During day
time operations the instrument operation team might change the focal plane
state for the next day's observation. Generally these changes disable fiber positioners
(that are malfunctioning) or enable fiber positioners (which we believe to be
now working). Occasionally positioners don't change in state but do
get moved, which changes the regions of the focal plane to avoid collisions. 
All of these updates get absorbed into the focal plane model used as input for
\fiberassign for the next night's observing. See Section 5.13 of \cite{2023AJ...SurveyOperationsDark}
for more details on the focal plane tracking.

In \fiberassign the focal plane state is loaded using the provided \texttt{RUNDATE} parameter.
\fiberassign also accepts an \texttt{OBSDATE} parameter, used as a planning date for computing 
the field rotation of an assigned tile. It is not the \textit{true} time of observation. At the start of DESI Run 1a 
\texttt{OBSDATE} was fixed at 2022 July 1 for all tiles, and was later changed to one year after the run date. The value
of \texttt{OBSDATE} used for a given tile is is recorded in the \texttt{FA\_PLAN} keyword of the output header. 
The field rotation computed by \texttt{fiberassign}
is therefore approximate but sufficient for determining which targets a positioner can reach.
When positioning the fibers Platemaker recomputes the transformation for target positions using the actual time of observation.

Stuck positioners deserve particular mention. 
Because \fiberassign checks whether each stuck positioner happens to fall on a valid SKY location 
(step 1 of Section \ref{sec:full}), these otherwise unusable fibers supply most of the sky fibers on a typical tile (Table \ref{table:requirements}),
which frees working positioners for SCIENCE targets.

\section{Analysis} \label{sec:analysis}
The DESI Survey is planned to run for a total of eight years: a five year
original set of tiles defined as Run 1a, and an extension set of tiles denoted
Run 1b (which started before we completed all Run 1a tiles to maintain survey efficiency). 
For this analysis
we consider \textit{all} tiles (both Run 1a and Run 1b) observed from the start of the main survey (on May 14, 2021) until the end of
Run 1a (on April 14, 2026), which corresponds with the dataset to be released
in the forthcoming Data Release 3. This dataset includes 10161 \dark, 7255 \bright, 1404 \texttt{DARK1B} and 1160 \texttt{BRIGHT1B}
tiles.

\subsection{Assignment Statistics}

\begin{deluxetable}{l||c|c c c}[ht!]
\tablecaption{Table of completeness of assignment for each main DESI survey target-type, by public data release. Completeness is defined as the number of targets that \textit{get} at least one assignment divided by the total number of targets that \textit{could get} at least one assignment. The denominator is reported here as ``Assignable Targets''. \texttt{LGE} and some \texttt{MWS\_ANY} targets are only observable on Run 1b tiles, so were not observable in data included in DR1 or DR2. \label{table:completeness}}
\tablehead{
\colhead{Target Class} & \colhead{Assignable Targets} & \colhead{DR1} &  \colhead{DR2}   & \colhead{DR3}
}
\startdata
\multicolumn{4}{c}{Main \dark~targets}                         \\ \hline
\texttt{QSO} 	&	 4,732,008 	    &	0.447  	&	0.780  	&	0.991   \\ 
\texttt{LGE} 	&	 1,930,730   	&	 	    &	     	&	0.776 \\
\texttt{LRG} 	&	 9,511,318 	    &	0.302  	&	0.624  	&	0.893  \\
\texttt{ELG\_HIP} 	&	 3,656,373 	&	0.330  	&	0.660  	&	0.922 	\\	
\texttt{ELG\_LOP}   &	 29,507,349 &	0.173  	&	0.432  	&	0.715 	\\	
\texttt{ELG\_VLO} 	&	 7,042,799 	&	0.086  	&	0.245  	&	0.464 	\\
\hline
\multicolumn{4}{c}{Main \bright~targets}                       \\ \hline
\texttt{BGS\_ANY} 	        &	 20,772,758 	&	0.314  	&	0.639  	&	0.834 \\
\texttt{BGS\_BRIGHT} 	    &	 12,817,569 	&	0.361  	&	0.709  	&	0.886 	\\	
\texttt{BGS\_FAINT} 	    &	 7,908,914 	    &	0.237  	&	0.527  	&	0.750 	\\
\texttt{MWS\_ANY} (Run 1a) 	&	 25,922,948 	&	0.093  	&	0.228  	&	0.373 \\
\texttt{MWS\_ANY} (Run 1b) 	&	 2,361,252  	&	 	    &	 	    &	0.396
\enddata
\end{deluxetable}

Using the generated fiber assignment files from Run 1a, we compile the completeness
statistics for the parent target classes: \texttt{LRG},  \texttt{ELG},  \texttt{QSO},  \texttt{LGE},
\texttt{BGS\_ANY}, and \texttt{MWS\_ANY}. For the \texttt{MWS} targets we report all \texttt{MWS} subtypes as a single value
for clarity. For \texttt{BGS} targets we report both the complete set of targets (\texttt{BGS\_ANY}) as well as two subdivisions based on target magnitude (\texttt{BGS\_BRIGHT}, \texttt{BGS\_FAINT}). DESI large scale structure analysis splits the \texttt{ELG} class
into subsamples; these received different priorities on assignment and we split them here as well.
\texttt{LGE} are Run 1b only targets, and can only be observed on Run 1b tiles. We define the completeness
as the number of targets assigned to a fiber divided by the total number of targets that have at least one potential assignment throughout
the entire five years.
The completeness results are reported in Table \ref{table:completeness}. Compare the completeness to Table \ref{table:priority},
validating that the priority based scheme ensures that higher priority targets achieve their efficiency goals more quickly than
lower priority targets with the latter ``catching up'' the longer the survey runs.

It is important to note that the number of assignable targets
reported are the number of targets
\textit{targeted} as that class without reference to any post-observation classification
results. Reporting this number
this way is motivated by the fact that the full priority input to \fiberassign is set 
based only on the input target class.
These target classes are not generally mutually exclusive, and some objects targeted
as one class might be targeted as another. In that case, a target receives the priority
corresponding to the highest priority of all classes it is targeted as. 

\texttt{QSO} targets are an exception and do not generally follow this
scheme. As noted in Section \ref{sec:targ_and_prior}, in DESI some \texttt{QSO} targets 
are requested to have more than one observation. In more detail, \texttt{QSO}s
that receive (from the DESI redshift estimation pipeline) a
confident quasar classification with a redshift greater than 2.1 after their first exposure
are requested to have at least four
total exposures (and by necessity at least four fiber assignments). This number of requested exposures
was raised to six when Run 1b was started. These targets are considered as ``Lyman-$\alpha$'' quasars (\texttt{Ly$\alpha$ QSO}): quasars
that are high enough redshift for the Lyman-$\alpha$ forest to be visible in the DESI spectrograph.
These targets are then moved to a new priority level
slightly below an unobserved \texttt{QSO} target, but more than the ``done'' targets, ensuring that they
will be prioritized for re-observation over observation of new targets of other target-type. 
There are some additional mid-redshift \texttt{QSO} targets that are allowed an additional
observation after the first, but lower priority than other target classes. In general,
\texttt{QSO} targets are the only targets whose input to \fiberassign is affected by results of the actual observation.
The priority update procedure is outlined in more detail in Section 6.3.3 of \cite{2023AJ...SurveyOperationsDark}; see
Table \ref{table:priority} for a comparison of the \texttt{Ly$\alpha$ QSO} target priority
relative to the other \dark~target-types.

\begin{figure}
\includegraphics[width=\columnwidth]{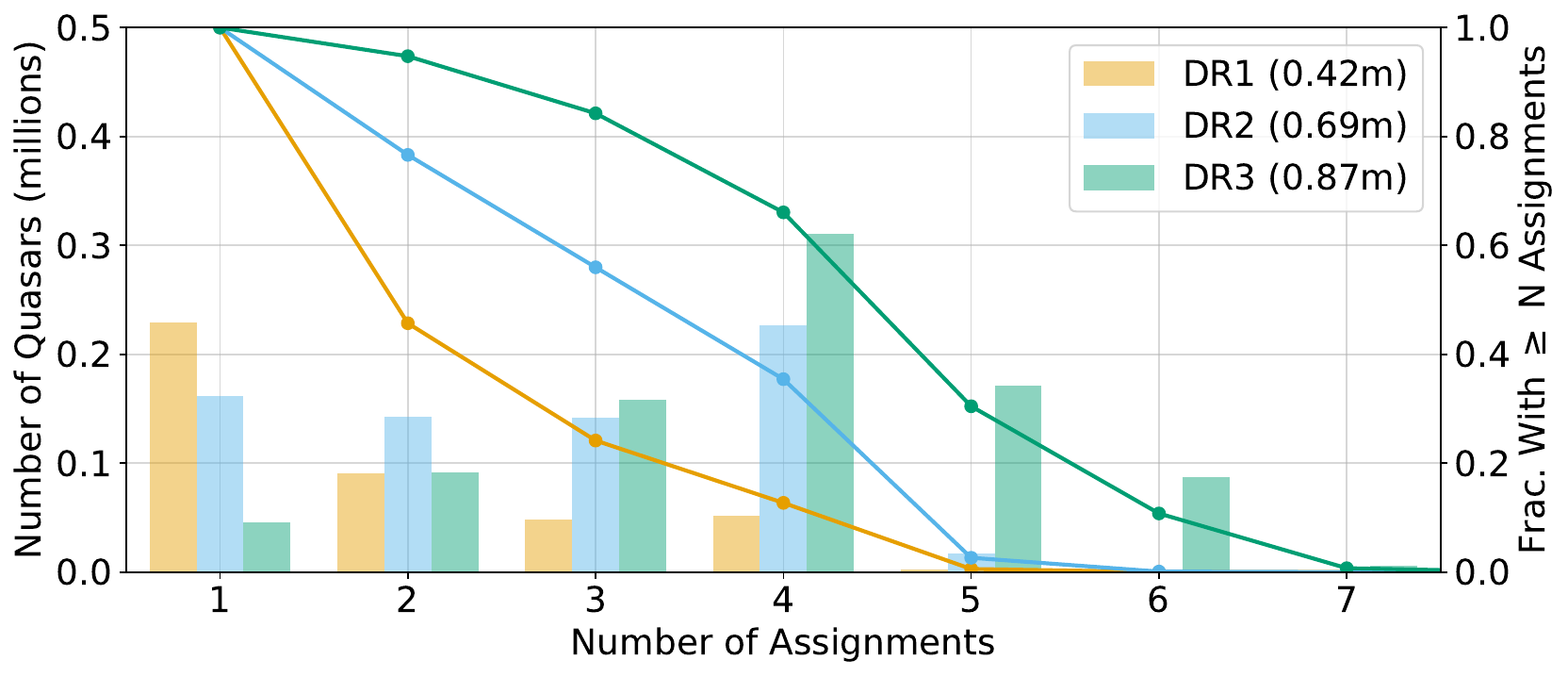}
\caption{ Histogram of number of \texttt{QSO} targets confirmed with redshift greater than 2.1 and the number of total assignments they through the end of Run 1a. Each number of assignments has three bars corresponding to the three public data releases of Run 1a. Through DR2 these high redshift quasars were requested to have four total assignments; this number was increased to six with the start of the Run 1b program at the start of year 5 (reflected as an increase in the number of five and six assignment \texttt{QSO}s in DR3). On a twin axis is a plot of the fraction of these targets that have at least $N$ number of assignments.
\label{fig:qso_assign}}
\end{figure}

In order to check \fiberassign's efficiency at ensuring the \texttt{Ly$\alpha$ QSO} targets get
their requested number of exposures, we plot (in Figure \ref{fig:qso_assign}) the number of total assignments for confirmed
Lyman-$\alpha$ quasars at the three public data releases annotated in Table \ref{table:completeness}. 
This is a histogram of the number of \texttt{QSO} targets (confirmed as being a quasar with redshift greater than 2.1) 
that receive each number of assignments. The original requirement for four assignments is responsible for the peak
at $N = 4$, especially by the end of Run 1a, while the spread across $N=5, 6$ is a result of the increase in the
last year of observation to a requirement for six observations instead. 
Note that the bars at fixed $N$ need not grow monotonically between data releases: a quasar with one assignment in DR1 moves to a higher-$N$ bin once it 
is reobserved, so the low-$N$ bins are depleted as depth builds even while new area adds newly identified quasars to them.
Additionally
plotted on a twin axis is the fraction of these \texttt{QSO} targets that have at least
$N$ assignments. By the end of Run 1a we have been successful at achieving our
goal of at least four assignments for a majority of these objects.

We also determine some statistics about success rate of meeting per tile SKY and STANDARD
requirements.  We use the same set of tiles and determine which of the finally assigned targets are SKY, SUPPSKY and 
STANDARD. Since \fiberassign checks stuck positioners for valid sky locations, we include stuck but valid positioners
as SKY targets for this analysis and label them STUCK. We then determine the petal number and slitblock number of each 
of these assigned target's fibers. The results of this study are reported in Table \ref{table:requirements},
where we report the average and median number of that target class assigned to a petal and to a slitblock. The third
column in each subsection is the percent of petals or slitblocks that meet their requirements, noting that
we do not have a per slitblock requirement for STANDARD targets. The input requirements are the DESI defaults: 
40 SKY targets per petal, 1 SKY target per slitblock and 10 STANDARDs per petal. The table is split by \dark~ and \bright~ programs because many STANDARD targets in the
\bright~ program double as \texttt{MWS} SCIENCE targets. This would slightly skew the statistics when the programs are combined
since these targets are primarily assigned in the SCIENCE stage \textit{before} the STANDARD stage (thus ignoring the STANDARD
requirements).

We would like to emphasize a few things in Table \ref{table:requirements}. First the table, 
reports low numbers of SKY or SUPPSKY targets, but this is not a concern. Since \fiberassign
does consider the STUCK fibers as valid sky locations, and will not \textit{force} assign calibration targets in excess
of requirements, it means that very few SKY/SUPPSKY targets are assigned in the free assignment stage. This is
a result indicative that we are preferentially filling the focal plane with SCIENCE (and STANDARD) targets before attempting SKY target
assignment: the free assignment of SKY targets only consider available positioners remaining after the assignment of the former target categories.
Secondly, the slitblock requirement is only met 25\% of the time. This requirement is very restrictive, 
and the positions of STUCK positioners (while helping significantly with the per
petal minimums) do not help as much in that regime. The slitblock minimums are ones that we consider in DESI 
useful to meet, but not required (unlike the per petal requirements, which we want to meet as often as possible).
Due to the slitblock division relative to the focal plane and the position of both SCIENCE and SKY targets it is
significantly less likely to be able to get one SKY fiber in \textit{every} slitblock.

\begin{deluxetable*}{c|l|| l c r | l c r}
\tablecaption{Table of SKY, SUPPSKY, and STANDARD statistics computed through the end of Run 1a. STUCK refers
to stuck or disabled positioners that \fiberassign determines fall on valid SKY locations, and so count towards meeting SKY requirements. We tally the number of fibers assigned to each calibration target in each petal and slitblock in all tiles, computing the average and median number of targets assigned to each.  We then compute the number of times that a target-type meets its requested input number: 40 SKY targets per petal, 1 SKY target per slitblock and 10 STANDARD targets per petal. There is no STANDARD requirement per slitblock. 
\label{table:requirements}}
\tablehead{
\colhead{} & \colhead{} & \multicolumn{3}{c}{Petal} & \multicolumn{3}{c}{Slitblock} \\
\cline{3-5} \cline{6-8}
\colhead{} & \colhead{Target} & \colhead{Average}  & \colhead{Median} & \colhead{\% Meets Min.} & \colhead{Average}  & \colhead{Median} & \colhead{\% Meets Min.}
}
\startdata
\multirow{5}{3.5em}{\texttt{DARK}} & SKY 		 &		 7 	 & 	 7 	 & 	~  	 & 	 1 	 & 	 0 	 & 	    \\
& SUPPSKY                    &		 0 	 & 	 0 	 & 	  	~ & 	 0 	 & 	 0 	 & 	    \\
& STUCK                      &		 50 	 & 	 47 	 & 	 ~ 	 & 	 6 	 & 	 0 	 & 	      \\ \cline{2-8}
& SKY + SUPPSKY + STUCK      &		 58 	 & 	 53 	 & 	 100.0 	 & 	 7 	 & 	 0 	 & 	 25.0     \\ \cline{2-8}
& STANDARD     &        10 	 & 	 10 	 & 	 99.416 	 \\ \hline
\multirow{5}{3.5em}{\texttt{BRIGHT}} & SKY 		 &		 15 	 & 	 14 	 & 	~ 	 & 	 2 	 & 	 0 	 & 	   \\
& SUPPSKY      &		 0 	 & 	 0 	 & 	  	~ & 	 0 	 & 	 0 	 & 	   \\
& STUCK        &		51 	 & 	 47 	 & 	  	~ & 	 6 	 & 	 0 	 & 	     \\ \cline{2-8}
& SKY + SUPPSKY + STUCK      & 66 	 & 	 64 	 & 	 100.0 	 & 	 8 	 & 	 0 	 & 	 25.0 \\ \cline{2-8}
& STANDARD     &        12 	 & 	 10 	 & 	 99.36 	 \\
\enddata
\end{deluxetable*}
\subsection{Runtime}

\begin{figure}
\includegraphics[width=\columnwidth]{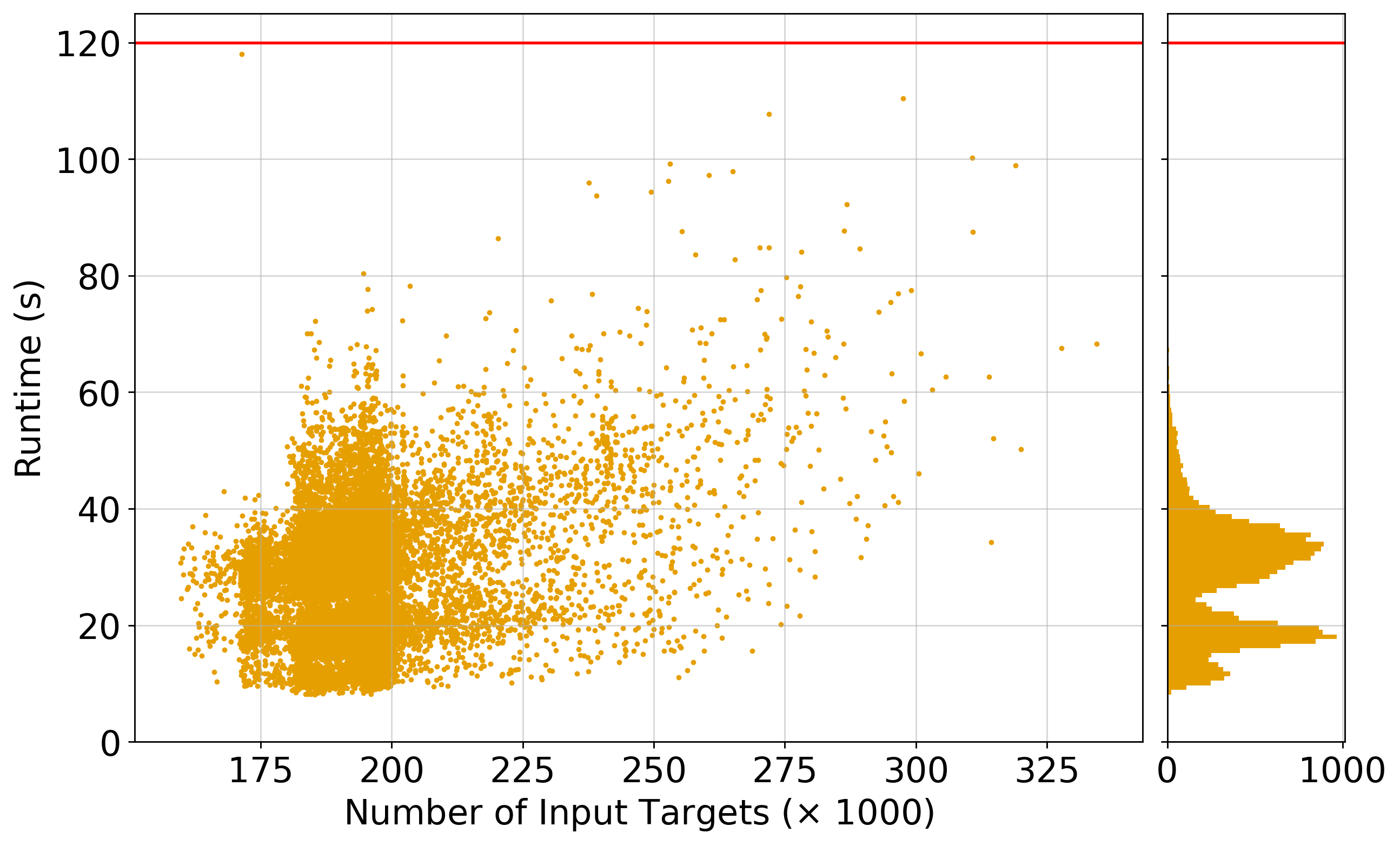}
\caption{Plot of the reported runtime of the \fiberassign algorithm \textit{in situ} at Kitt Peak National Observatory through the end of Run 1a. \fiberassign operates in two stages: loading a global
catalog of targets and then running the actual assignment itself. The points plotted here represent the total runtime of \fiberassign including both steps, and are plotted against the number of potentially assignable targets on the requested tile. $\approx 0.01$\% of tiles have runtimes including the global catalog read that are longer than the nominal 120s allocated for tile design, denoted by the horizontal red line. Bimodality in runtimes is due to changes in the computer configuration over the course of the survey.
\label{fig:timing}}
\end{figure}

A core requirement for \fiberassign is that we are able to design a tile shortly before it is observed without adding overhead between exposures. 
In DESI operations, the NFS selects the next tile roughly two minutes before the current exposure is expected to end, 
and \fiberassign is run on that tile while the current exposure finishes \citep[see Section 5.6 of][]{2023AJ...SurveyOperationsDark}. 
The assignment must therefore be complete, from start to end, within the two minutes allocated for this step, 
so that the tile is ready when the telescope begins slewing to the next field. 
A typical tile is designed in roughly thirty seconds; the two-minute allocation provides margin for dense fields and for occasional latency in reading the input catalogs.

Figure \ref{fig:timing} shows the runtime of all main survey DESI tiles in Run 1a. We collect these runtimes from the output logs of each \fiberassign run
from the original run at Kitt Peak National Observatory (KPNO),
which reports checkpoints in timing to tenth of a second precision. \fiberassign operates in two stages: a first
step that loads a global
catalog of targets to pare it down to only targets on the tile to be assigned, and then a second step which runs the actual assignment itself.
Both steps must be completed before the next tile is ready to observe, so we report total timings that include both stages, 
plotted in terms of number of potential targets on a given tile.
There is
a correlation between number of targets and runtime, both in the I/O steps and in the assignment algorithm. The latter is
caused by the time scaling of sort algorithms, list iteration, and distance calculations with number of targets to check.
Even when including the I/O time, only $\approx 0.01\%$ of all tiles exceed the 120s allocation. This is the interval relevant to operations: 
the time between the NFS requesting a tile and \fiberassign reporting it ready to observe.
It does not include the quality assurance checks that run on each tile afterwards. There is a pronounced
bimodality in the runtimes as a result of changing computer configurations at KPNO.

\section{Code Implementation and Availability} \label{sec:implementation}
\fiberassign is available publicly at \url{https://github.com/desihub/fiberassign}. \fiberassign
is open source software licensed under a BSD-3 Clause License.\footnote{\url{https://opensource.org/license/BSD-3-clause}}

The core \fiberassign algorithm is implemented in C++11 \citep{cpp11} and supports parallelization over the
multiple tile case using OpenMP \citep{1998IEEEComput.Sci.Eng....OpenMPIndustryStandard}. This
C++11 library is bound to a python interface using \texttt{pybind11}\citep{pybind11}.
The python interface is used for all helper functions, including
assembling target catalogs, trimming target lists, determining \fiberassign target-type
from the input target-type, and reading and writing files. It also serves as the main
entry point to the \fiberassign software.
The underlying 
C++11 code is survey-independent but the python front end 
includes DESI-specific tooling that assists in processing the DESI
targeting catalogs into the form expected by \fiberassign. 

\subsection{A Note on Reproducibility}
In order to perform accurate cosmological analyses, it is necessary to ``rerun'' the \fiberassign algorithm
on either mock data or on the real data but using newly re-generated SUBPRIORITY values. By re-randomizing
the SUBPRIORITY values we are able to probe the effects that fiber assignment has on the
likelihood of observing any chosen pair of galaxies; see \cite{2025J.Cosmol.Astropart.Phys....ProductionAlternateRealizations}
for more details. This analysis requires that every 
version of \fiberassign is backwards reproducible for any tile assigned in any previous version.

Occasionally some buggy or otherwise unintended behavior in \fiberassign is fixed, but the reproducibility 
requirement necessitates switches to reproduce the buggy behavior. Most of these bugs were in the DESI tooling,
but at least one was in the C++11 implementation of the \fiberassign algorithm and is of relevance here.
The original implementation used \texttt{::abs} to determine the minimum reachable distance ($r_{min}$) of
each fiber positioner. For most of the survey, \fiberassign was built using \texttt{GCC} 11 in which \texttt{::abs} casts $r_{min}$ to an integer before calling absolute value. 
This caused errors in assignments due to an incorrect distance calculation, but
was fixed in version \texttt{5.8.0} by using \texttt{::fabs} in place of \texttt{::abs}. 
Later versions of the \texttt{GCC} C++ compiler, for example \texttt{GCC} 13, overload \texttt{::abs}
to correctly call the floating point absolute value when necessary. 

91.1\% of the main \bright~ and \dark~
tiles from Run 1a (every tile designed on or before April 26, 2025) were affected by this bug.
94.1\% of these affected tiles had at least one positioner assigned to a different target than it would otherwise
due to this buggy distance calculation; the remaining 5.9\% only had changes in the potential assignments
for that tile (but not the final assignments). The median number of positioners affected on the tiles
that did change assignments is 3 while the tile with the most significant change had 15 positioners
assigned to different targets than they otherwise would have been in the correct implementation.
To reproduce these buggy assignments we force a reproduction of the buggy behavior for these tiles, 
but for all tiles moving forward we use the bug-fixed version of \fiberassign.

\section{Conclusion}\label{sec:conclusion}
In this work we introduced \fiberassign, the fiber assignment algorithm and software in use in the DESI survey.
\fiberassign is a greedy, priority focused, algorithm for determining which fibers should get assigned to 
which targets. It includes functionality to balance targets across multiple overlapping tiles while
still maintaining total assignment statistics (a mode not used in DESI operations). It accepts a target number of assignments for 
calibration targets, namely SKY and STANDARD, at both the petal and slitblock levels. 
\fiberassign is written to be performant and entirely deterministic and reproducible
for the entirety of the DESI survey, even under changing requirements. We demonstrate that
\fiberassign is both fast, being able to assign tiles on-the-fly each night of
observation, and sufficient for DESI science goals, meeting its requested number of calibration targets per petal
over 99\% of the time while successfully assigning SCIENCE targets in a priority focused manner.

The analysis of performance in this work was conducted using the \fiberassign output 
files for the entirety of the five year DESI survey. These files will be released
publicly in DESI's forthcoming DR3, although a subset of the same files are available 
in DR1 and the forthcoming DR2. Code to reproduce the plots and tables is 
available at \url{https://github.com/desihub/fiberassignpaper}.

\begin{acknowledgments}
This material is based upon work supported by the U.S. Department of Energy (DOE), Office of Science, Office of High-Energy Physics, under Contract No. DE–AC02–05CH11231, and by the National Energy Research Scientific Computing Center, a DOE Office of Science User Facility under the same contract. Additional support for DESI was provided by the U.S. National Science Foundation (NSF), Division of Astronomical Sciences under Contract No. AST-0950945 to the NSF’s National Optical-Infrared Astronomy Research Laboratory; the Science and Technology Facilities Council of the United Kingdom; the Gordon and Betty Moore Foundation; the Heising-Simons Foundation; the French Alternative Energies and Atomic Energy Commission (CEA); the Secretariat of Science, Humanities, Technology and Innovation (SECIHTI) of Mexico; the Ministry of Science, Innovation and Universities of Spain (MICIU/AEI/10.13039/501100011033), and by the DESI Member Institutions: \url{https://www.desi.lbl.gov/collaborating-institutions}. Any opinions, findings, and conclusions or recommendations expressed in this material are those of the author(s) and do not necessarily reflect the views of the U. S. National Science Foundation, the U. S. Department of Energy, or any of the listed funding agencies.

The authors are honored to be permitted to conduct scientific research on I'oligam Du'ag (Kitt Peak), a mountain with particular significance to the Tohono O’odham Nation.

The authors would also like to acknowledge Arthur Stril, Cyrille Doux, Louis Garrigue, Lucas Pinol
for their contributions and input during early development.

\end{acknowledgments}

\begin{contribution}
D. Green was responsible for writing and submitting the manuscript and is the current \fiberassign
maintainer.
The original implementation of \fiberassign was written by M. White. 
Later refinements and rewrites representing the first DESI version were undertaken by R. Cahn and T. Kisner. 
S. Eftekharzadeh and A. Raichoor were responsible for writing DESI specific tooling; S. Eftekharzadeh maintained/ran \fiberassign during commissioning and A. Raichoor during survey validation and the five-year DESI survey. A. Raichoor also developed the operations and reproducibility checking code.
C. Lamman was responsible for extensive testing during early survey operations to optimize
assignment rates.
D. Lang, S. Bailey and J. Forero-Romero were additionally responsible for \fiberassign maintenance and feature implementation.

The remaining authors are members of the DESI collaboration.

\end{contribution}

\facility{Mayall (DESI)}

\software{\texttt{numpy} \citep{2020Nature...ArrayProgrammingNumPy}, 
\texttt{astropy} \citep{2013Astron.Astrophys....AstropyCommunityPython, 2018Astron.J....AstropyProjectBuilding, 2022Astrophys.J....AstropyProjectSustaining},
\texttt{scipy} \citep{2020NatMethods...SciPy10Fundamental}, \texttt{pybind11} \citep{pybind11},  
\texttt{C++11}\citep{cpp11}, \texttt{OpenMP} \citep{1998IEEEComput.Sci.Eng....OpenMPIndustryStandard}, \texttt{healpy} \citep{2005Astrophys.J....HEALPixFrameworkHighResolution, 2019JOSS...HealpyEqualArea}, \texttt{matplotlib} \citep{2007Comput.Sci.Eng....Matplotlib2DGraphics}, \texttt{fitsio} \citep{fitsio, 2010Astrophys.SourceCodeLibr....CFITSIOFITSFile}, \texttt{pyyaml} \citep{pyyaml}
}

\appendix

\section{Multi-tile Mode}\label{app:multitile}
Section \ref{sec:general_algo} describes the \fiberassign algorithm in single tile mode, that is,
each tile is assigned individually without reference to any other tiles. This is how \fiberassign
is run in the DESI survey. \fiberassign also defines a ``Multi-tile'' mode, which does 
some optimization of assignments considering multiple, overlapping, tiles all at once. 
Multi-tile mode changes the algorithmic steps defined in Sections \ref{sec:free_assign} and
\ref{sec:force_assign} and additionally inserts a new step in between to help
optimize for multiple tiles. The new step is outlined in Section \ref{sec:redist},
the changes to the algorithm as a whole are outlined in Section \ref{sec:changes}.

\subsection{Redistribution of Fibers} \label{sec:redist}
Section \ref{sec:free_assign} describes the most general form of the \fiberassign algorithm,
where a set of positioners is matched to a set of targets. This set of positioners can either be a set
of positioners on a single tile or a set of positioners across multiple tiles. In both cases the 
free assignment of positioners works similarly, and \fiberassign recognizes
that positioners only collide with other positioners on the same tile. 
In the multiple tile case, positioners on individual tiles are still assigned according to the algorithm of
Section \ref{sec:free_assign} but tiles are assigned sequentially
from lowest tile ID to highest. 

However, due to the tile ordering and priority-first ordering, tiles assigned 
earlier will be overrepresented targets while later tiles might be underrepresented.
In this case \fiberassign
performs a redistribution step to further optimize fiber assignment. This step is not necessary
in single tile mode, or if the input tiles do not overlap, as neither of these cases present
this problem where targets are known to \fiberassign to appear on multiple tiles. 
The goal of the redistribution is to try and equalize the total number of
targets assigned to each tile, preemptively ``bumping'' targets before the force assignment step. 
The redistribution step is only performed on SCIENCE targets,
as other targets are allowed to be freely reobserved as many times as necessary for
instrumental calibration purposes.
As noted, some targets can be both SCIENCE and STANDARD. We only redistribute SCIENCE targets
that are not dual class targets.

In the redistribution step we iterate
over tiles from first to last, skipping any unassigned tiles, and order all \textit{assigned} targets on that tile
in inverse priority order, from lowest to highest. For each target on that tile we check if 
there is a later tile with a free positioner that could assign this target. If there is
a free positioner, and the new potential petal assignment has more \textit{unassigned}
fibers than the petal the target is currently assigned to, we unassign that target
from its current location and move it to the later location. This latter
condition helps ensure that the number of assigned targets per tile actually equalizes
in this step, rather than moving every single target possible to a later tile.

\begin{figure}[ht!]
\centering
\includegraphics[width=0.93\columnwidth]{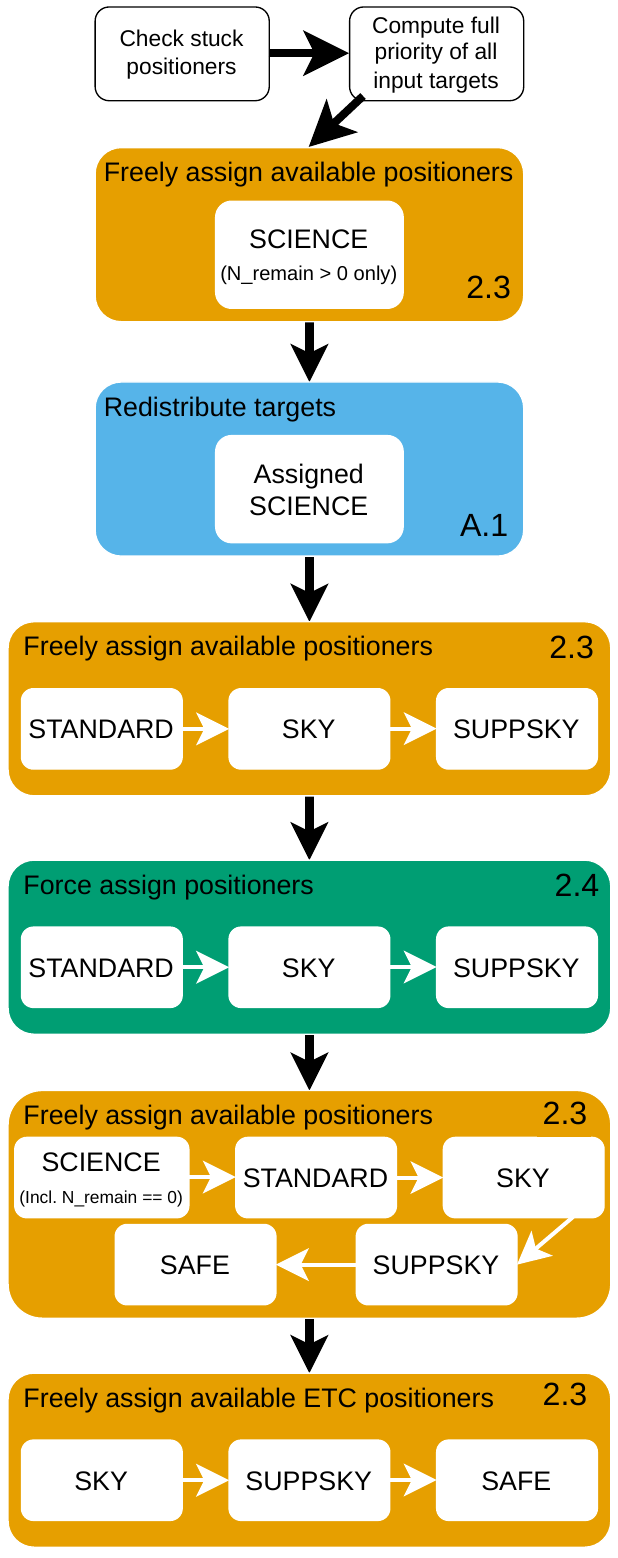}
\caption{A flowchart of the \fiberassign algorithm when running in Multi-tile mode. Flowchart is similar to Figure \ref{fig:flowchart}, but includes the redistribution of assigned targets step that is unique to this mode. \label{fig:flowchart_full}}
\end{figure}

\subsection{Changes to \fiberassign for Multi-tile Mode}\label{sec:changes}
Here, we enumerate some changes to the \fiberassign for Multi-tile mode. An updated flowchart
for Multi-tile mode is included in Figure \ref{fig:flowchart_full}, which can be compared
to Figure \ref{fig:flowchart} for ease of comparison between the two.

The first, and most important, change to \fiberassign is the addition of the redistribution 
of targets, Section \ref{sec:redist}, in between freely assigning SCIENCE targets and
the free assignment of the calibration targets (between steps 3 and 4 of Section \ref{sec:full}). This step tries to preemptively
move some SCIENCE targets to later tiles, to allow more free assignment of calibration
targets and less bumping of SCIENCE targets when they are force assigned.

Changes to the free and force assignment steps are more subtle. Both steps
iterate over all input tiles in sequential order, where tiles are ordered by their
unique TILEID, assigning each tile one at a time given the algorithm already described.
In order to accurately track target priorities in Multi-tile mode, \fiberassign also 
internally tracks $N_{remain}$ after each successful assignment.
Once a target is assigned to a fiber $N_{remain}$ is decreased by one
on the assumption there will be a successful observation. This changes
the target's priority for the later tiles in the loop.

When targets are removed for a force assignment, we add an additional 
check in Multi-tile mode. If the removed target has a potential assignment on a later tile we
reassign that target to the later tile. 
If the removed target does not have a later reassignment, or there
are no future tiles to assign, then it does not get a new assignment and is simply
unassigned from the current tile in the same manner as single tile mode.

\section{\fiberassign Output Data Models}\label{appendix:datamodel}
In this appendix we include the data models for the five HDUs in the \fiberassign output file. These tables are presented
in HDU order in the output FITS file: \texttt{FIBERASSIGN} (Table \ref{table:fiberassign_dm}), \texttt{SKY\_MONITOR} (Table \ref{table:sky_monitor_dm}), \texttt{GFA\_TARGETS} (Table \ref{table:gfa_targ_dm}), \texttt{TARGETS} (Table \ref{table:targets_dm}), and \texttt{POTENTIAL\_ASSIGNMENTS}. For brevity, we do not duplicate the columns output from \fiberassign that are already documented in Table \ref{table:fassign}, and instead
note where appropriate the columns taken from that table. The \texttt{POTENTIAL\_ASSIGNMENTS} HDU consists only of the \texttt{TARGETID}, \texttt{LOCATION}, and \texttt{FIBER} rows of that table, so does not have its own table.

The \texttt{FIBERASSIGN} HDU is 5000 elements long, and contains one row for each of the 5000 POS type
positioners consisting
of assignment information from \fiberassign concatenated with information from the DESI targeting catalogs.
\texttt{SKY\_MONITOR} is similar, but only for the 20 ETC positioners and a different set of targeting
information. The \texttt{GFA\_TARGETS} and \texttt{TARGETS} HDUs contain targeting information for all targets reachable by at least one fiber positioner, whether they are assigned or not.

The \texttt{GFA\_TARGETS} HDU is unique in that contains no information from \fiberassign
itself. It is a list of all targets that are valid for the Guide-Focus-Alignment (GFA) cameras
used in the DESI survey to focus the telescope and to guide the telescope during
an exposure. There are ten GFA cameras mounted on the DESI focal plane: one per petal. Six of these
are specifically for guiding while the other four are for focus and alignment and are used
as wavefront sensors.
The GFA cameras are described in detail in Section 2.4 of \cite{2023Astron.J....RoboticMultiobjectFocal}.
The optical corrector that uses data from the GFA cameras is described in \cite{2024Astron.J....OpticalCorrectorDark}.

Some of the columns in these HDUs are propagated from the input catalogs for use by PlateMaker
to position the positioners on the assigned targets.
Specifically, PlateMaker uses the \texttt{TARGET\_RA}, \texttt{TARGET\_DEC}, \texttt{TARGET\_RA\_IVAR}, \texttt{TARGET\_DEC\_IVAR}, 
\texttt{PLATE\_RA}, \texttt{PLATE\_DEC}, \texttt{PMRA\_RA}, \texttt{PMRA\_DEC}, \texttt{PMRARA\_IVAR}, and \texttt{PMRADEC\_IVAR}
columns associated with any assigned targets. PlateMaker uses the assignments in both the \texttt{FIBERASSIGN} and the \texttt{SKYMONITOR}
HDUs 
The PlateMaker software is described in detail in \cite{2023Astron.J....AstrometricCalibrationPerformance}.


\startlongtable
\begin{deluxetable*}{lccp{\dimexpr\textwidth-240pt\relax}}
\tablecaption{Data model for the \texttt{FIBERASSIGN} HDU of \fiberassign. This HDU contains the final fiber-to-target assignments
for all 5000 POS type positioners.. \label{table:fiberassign_dm}}
\tablehead{
\colhead{Name} & \colhead{Type} & \colhead{Units} & \colhead{Description}
}
\startdata
\texttt{TARGETID}                        & int64   &     & Unique target ID \\
\texttt{FIBERSTATUS}                     & int32   &     & Fiber status mask \\
\texttt{TARGET\_RA}                      & float64 & deg & Target Right Ascension \\
\texttt{TARGET\_DEC}                     & float64 & deg & Target Declination \\
\texttt{PMRA}                            & float32 & mas yr$^{-1}$ & Proper motion in the RA direction (including $\cos$DEC) \\
\texttt{PMDEC}                           & float32 & mas yr$^{-1}$ & Proper motion in the DEC direction \\
\texttt{REF\_EPOCH}                      & float32 & yr  & Reference catalog reference epoch (eg, 2015.5 for Gaia DR2) \\
\texttt{OBJTYPE}                         & char[3] &     & One of [TGT, SKY, BAD, empty] \\
\texttt{PRIORITY}                        & int32   &     & Assignment priority \\
\texttt{SUBPRIORITY}                     & float64 &     & Assignment subpriority [0--1] \\
\texttt{OBSCONDITIONS}                   & int32   &     & Bitmask of allowed observing conditions \\
\texttt{RELEASE}                         & int16   &     & Legacy Surveys release number \\
\texttt{BRICKNAME}                       & char[8] &     & Legacy Surveys brick name \\
\texttt{BRICKID}                         & int32   &     & Legacy Surveys brick ID \\
\texttt{BRICK\_OBJID}                    & int32   &     & Legacy Surveys OBJID on that brick \\
\texttt{MORPHTYPE}                       & char[4] &     & Legacy Surveys morphological type \\
\texttt{EBV}                             & float32 & mag & Galactic extinction $E(B-V)$ reddening \\
\texttt{FLUX\_\{G, R, Z, W1, W2\}}       & float32 & nanomaggy & Flux in \{$g$, $r$, $z$, WISE W1, WISE W2\}-band \\
\texttt{FLUX\_IVAR\_\{G, R, Z, W1, W2\}}  & float32 & nanomaggy$^{-2}$ & Inverse variance of \texttt{FLUX\_\{G, R, Z, W1, W2\}} \\
\texttt{FIBERFLUX\_\{G, R, Z\}}  & float32 & nanomaggy & \{$g$, $r$, $z$\}-band object model flux for $1^{\prime\prime}$ seeing and $1.5^{\prime\prime}$  diameter fiber \\
\texttt{FIBERTOTFLUX\_\{G, R, Z\}} & float32 & nanomaggy & Like \texttt{FIBERFLUX\_\{G, R, Z\}} but including all objects overlapping this location \\
\texttt{MASKBITS}      & int16   &     & Bitmask from the imaging indicating potential issues \\
\texttt{SERSIC}        & float32 &     & Power-law index for the S\'ersic profile model \\
\texttt{SHAPE\_R}      & float32 & arcsec & Half-light radius of galaxy model for galaxy type \\
\texttt{SHAPE\_\{E1,E2\}}     & float32 &     & Ellipticity component \{1,2\} of galaxy model for galaxy type \\
\texttt{REF\_ID}       & int64   &     & Astrometric catalog reference ID (\texttt{SOURCE\_ID} from Gaia and SGA; built from TYC1, TYC2, TYC3 for Tycho2) \\
\texttt{REF\_CAT}      & char[2] &     & Reference catalog source for this star \\
\texttt{GAIA\_PHOT\_\{G, BP, RP\}\_MEAN\_MAG} & float32 & mag & Gaia \{G, BP, RP\} band mag \\
\texttt{PARALLAX}      & float32 & mas & Reference catalog parallax \\
\texttt{PHOTSYS}       & char[1] &     & ``N'' for the MzLS/BASS photometric system, ``S'' for DECaLS, ``G'' for Gaia, `` '' for stuck/broken fibers \\
\texttt{PRIORITY\_INIT} & int64  &     & Initial priority for this target in these \texttt{OBSCONDITIONS}\\
\texttt{NUMOBS\_INIT}   & int64  &     & Initial number of requested observations for this target in these \texttt{OBSCONDITIONS}\\
\texttt{DESI\_TARGET}  & int64   &     & \dark~survey and calibration bitmask \\
\texttt{BGS\_TARGET}   & int64   &     & Bright Galaxy Survey bitmask \\
\texttt{MWS\_TARGET}   & int64   &     & Milky Way Survey bitmask \\
\texttt{SCND\_TARGET}  & int64   &     & Secondary programs bitmask \\
\texttt{PLATE\_RA}     & float64 & deg & Right Ascension to be used by PlateMaker \\
\texttt{PLATE\_DEC}    & float64 & deg & Declination to be used by PlateMaker \\
\enddata
\tablecomments{In addition to the columns listed here, this HDU includes the columns \texttt{LOCATION}, \texttt{FIBER}, \texttt{PETAL\_LOC}, \texttt{DEVICE\_LOC}, \texttt{LAMBDA\_REF}, \texttt{FA\_TARGET}, \texttt{FA\_TYPE}, \texttt{FIBERASSIGN\_X}, and \texttt{FIBERASSIGN\_Y} from Table \ref{table:fassign}.}
\end{deluxetable*}
\startlongtable
\begin{deluxetable*}{lccp{\tabwidth}}
\tablecaption{Data model for the \texttt{SKY\_MONITOR} HDU of \fiberassign, which contains details for the targets assigned to the 20 ETC positioners. This is similar to the \texttt{FIBERASSIGN} HDU (see Table \ref{table:fiberassign_dm}). \label{table:sky_monitor_dm}}
\tablehead{
\colhead{Name} & \colhead{Type} & \colhead{Units} & \colhead{Description}
}
\startdata
\texttt{TARGETID}                        & int64   &     & Unique target ID \\
\texttt{BRICKID}                         & int32   &     & Legacy Surveys brick ID \\
\texttt{BRICK\_OBJID}                    & int32   &     & Legacy Surveys OBJID on that brick \\
\texttt{TARGET\_RA}                      & float64 & deg & Target Right Ascension \\
\texttt{TARGET\_DEC}                     & float64 & deg & Target Declination \\
\texttt{BRICKNAME}                       & char[8] &     & Legacy Surveys brick name \\
\texttt{FIBERSTATUS}                     & int32   &     & Fiber status mask \\
\texttt{PRIORITY}                        & int32   &     & Assignment priority \\
\texttt{SUBPRIORITY}                     & float64 &     & Assignment subpriority [0--1] \\
\texttt{FIBERFLUX\_\{G, R, Z\}}  & float32 & nanomaggy & \{$g$, $r$, $z$\}-band object model flux for $1^{\prime\prime}$ seeing and $1.5^{\prime\prime}$  diameter fiber \\
\enddata
\tablecomments{In addition to the columns listed here, this HDU includes the columns \texttt{LOCATION}, \texttt{FIBER}, \texttt{PETAL\_LOC}, \texttt{DEVICE\_LOC}, \texttt{FA\_TARGET}, \texttt{FA\_TYPE}, \texttt{FIBERASSIGN\_X}, and \texttt{FIBERASSIGN\_Y} from Table \ref{table:fassign}.}
\end{deluxetable*}
\startlongtable
\begin{deluxetable*}{lccp{\dimexpr\textwidth-300pt\relax}}
\tablecaption{Data model for the \texttt{GFA\_TARGETS} HDU of \fiberassign. This is an input of all possible targets that can be used by the GFA cameras. \label{table:gfa_targ_dm}}
\tablehead{
\colhead{Name} & \colhead{Type} & \colhead{Units} & \colhead{Description}
}
\startdata
\texttt{RELEASE}                         & int16   &     & Legacy Surveys release number \\
\texttt{TARGETID}                        & int64   &     & Unique target ID \\
\texttt{BRICKID}                         & int32   &     & Legacy Surveys brick ID \\
\texttt{BRICK\_OBJID}                    & int32   &     & Legacy Surveys OBJID on that brick \\
\texttt{TARGET\_RA}                      & float64 & deg & Target Right Ascension \\
\texttt{TARGET\_DEC}                     & float64 & deg & Target Declination \\
\texttt{TARGET\_RA\_IVAR}  & float32 & deg$^{-2}$ & Inverse variance of \texttt{TARGET\_RA} \\
\texttt{TARGET\_DEC\_IVAR} & float32 & deg$^{-2}$ & Inverse variance of \texttt{TARGET\_DEC} \\
\texttt{MORPHTYPE}                       & char[4] &     & Legacy Surveys morphological type \\
\texttt{MASKBITS}      & int16   &     & Bitmask from the imaging indicating potential issues \\
\texttt{FLUX\_\{G, R, Z\}}       & float32 & nanomaggy & Flux in \{$g$, $r$, $z$\}-band \\
\texttt{FLUX\_IVAR\_\{G, R, Z\}}  & float32 & nanomaggy$^{-2}$ & Inverse variance of \texttt{FLUX\_\{G, R, Z\}} \\
\texttt{REF\_ID}       & int64   &     & Astrometric catalog reference ID (\texttt{SOURCE\_ID} from Gaia and SGA; built from TYC1, TYC2, TYC3 for Tycho2) \\
\texttt{REF\_CAT}      & char[2] &     & Reference catalog source for this star \\
\texttt{REF\_EPOCH}                      & float32 & yr  & Reference catalog reference epoch (eg, 2015.5 for Gaia DR2) \\
\texttt{PARALLAX}      & float32 & mas & Reference catalog parallax \\
\texttt{PARALLAX\_IVAR}  & float32 & mas$^{-2}$ & Inverse variance of \texttt{PARALLAX} \\
\texttt{PMRA}                            & float32 & mas yr$^{-1}$ & Proper motion in the RA direction (including $\cos$DEC) \\
\texttt{PMDEC}                           & float32 & mas yr$^{-1}$ & Proper motion in the DEC direction \\
\texttt{PMRA\_IVAR}      & float32 & yr$^{2}$ mas$^{-2}$ & Inverse variance of \texttt{PMRA} \\
\texttt{PMDEC\_IVAR}     & float32 & yr$^{2}$ mas$^{-2}$ & Inverse variance of \texttt{PMDEC} \\
\texttt{GAIA\_PHOT\_\{G, BP, RP\}\_MEAN\_MAG} & float32 & mag & Gaia \{G, BP, RP\} band mag \\\texttt{GAIA\_PHOT\_\{G, BP, RP\}\_MEAN\_FLUX\_OVER\_ERROR}  & float32 & & Gaia \{G, BP, RP\} band signal-to-noise \\
\texttt{GAIA\_ASTROMETRIC\_EXCESS\_NOISE} & float32 & & Gaia astrometric excess noise \\
\texttt{URAT\_ID}        & int64   &     & URAT ID \\
\texttt{URAT\_SEP}       & float32 & arcsec & Distance separation to the URAT coordinates \\
\texttt{GAIA\_PHOT\_G\_N\_OBS} & int32 & & Gaia G band number of observations \\
\texttt{HPXPIXEL}        & int64   &     & HEALPixel containing GFA target \\
\texttt{GFA\_LOC}        & int16   &     & Covered GFA identifier \\
\texttt{GUIDE\_FLAG}     & int16   &     & GUIDING bitmask \\
\texttt{FOCUS\_FLAG}     & int16   &     & FOCUS bitmask \\
\texttt{ETC\_FLAG}       & int16   &     & ETC bitmask \\
\enddata
\end{deluxetable*}
\FloatBarrier
\startlongtable
\begin{deluxetable*}{lccp{\bigtabwidth}}
\tablecaption{Data model for the \texttt{TARGETS} HDU of \fiberassign. This is a table of all targets reachable by at least one fiber positioner.\label{table:targets_dm}}
\tablehead{
\colhead{Name} & \colhead{Type} & \colhead{Units} & \colhead{Description}
}
\startdata
\texttt{TARGETID}                        & int64   &     & Unique target ID \\
\texttt{RA}            & float64 & deg & Target Right Ascension \\
\texttt{DEC}           & float64 & deg & Target Declination \\
\texttt{PRIORITY}                        & int32   &     & Assignment priority \\
\texttt{SUBPRIORITY}                     & float64 &     & Assignment subpriority [0--1] \\
\texttt{OBSCONDITIONS}                   & int32   &     & Bitmask of allowed observing conditions \\
\texttt{DESI\_TARGET}  & int64   &     & \dark~survey and calibration bitmask \\
\texttt{BGS\_TARGET}   & int64   &     & Bright Galaxy Survey bitmask \\
\texttt{MWS\_TARGET}   & int64   &     & Milky Way Survey bitmask \\
\texttt{SCND\_TARGET}  & int64   &     & Secondary programs bitmask \\
\enddata
\tablecomments{In addition to the columns listed here, this HDU includes the columns \texttt{FA\_TARGET}, and \texttt{FA\_TYPE} from Table \ref{table:fassign}.}
\end{deluxetable*}

\bibliography{fiberassign, other_software, desi}{}
\bibliographystyle{aasjournalv7}

\allauthors
\end{document}